\documentclass[10pt,journal]{IEEEtran}
\usepackage{amsmath,amssymb,amsthm,bm}
\usepackage{algorithm,algorithmic,array,booktabs,cite,tabularx}
\usepackage{xr}
\usepackage{graphicx,xcolor,needspace}
\makeatletter
\@ifpackagelater{xr}{2024/12/21}
  {\externaldocument[supp-][nocite]{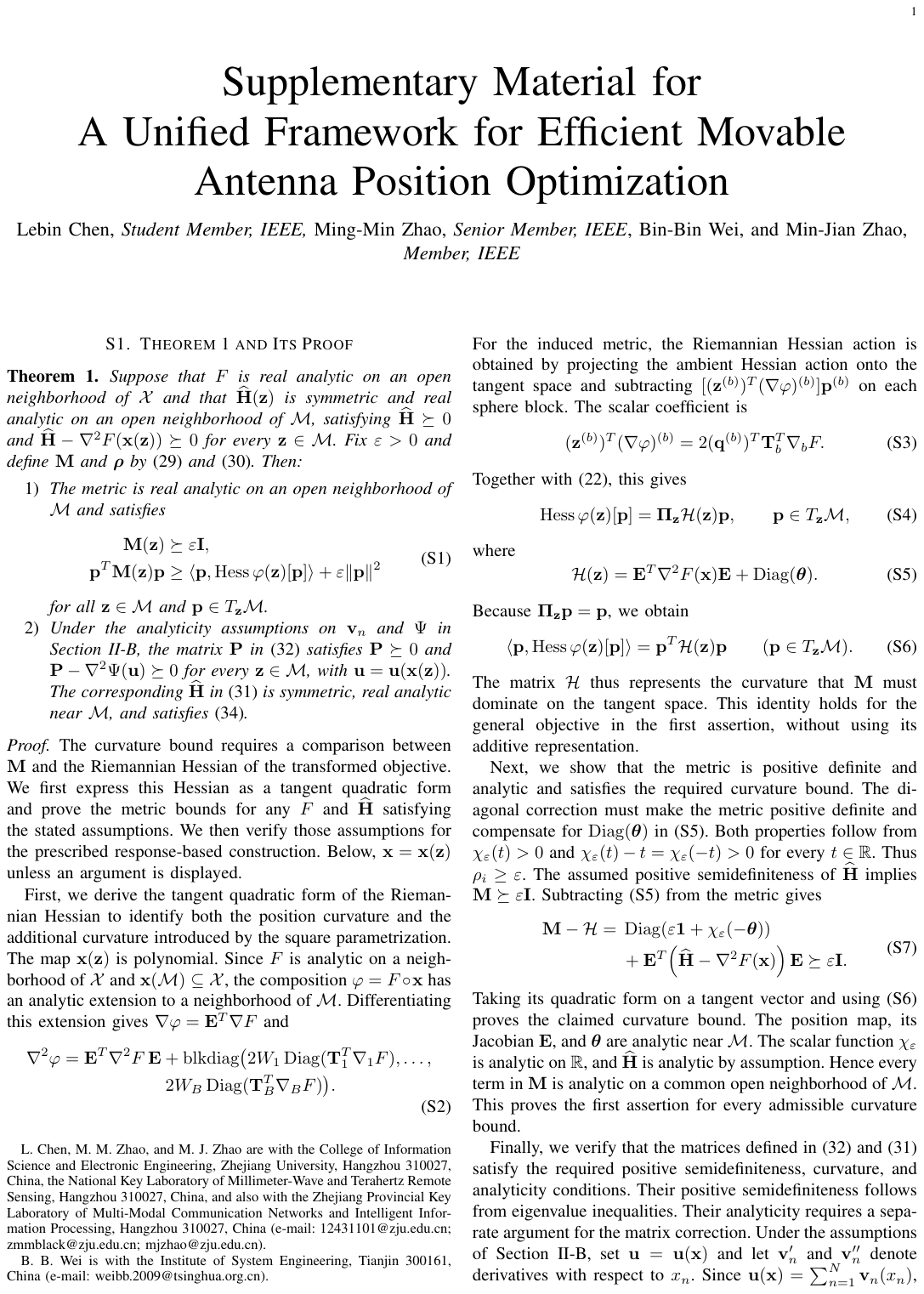}}
  {\externaldocument[supp-]{supplement}}
\makeatother
\usepackage[hidelinks]{hyperref}

\newtheorem{theorem}{Theorem}
\theoremstyle{definition}
\newtheorem{definition}{Definition}
\theoremstyle{plain}
\newtheorem*{remark}{Remark}

\newcommand{\bx}{\mathbf x}
\newcommand{\bz}{\mathbf z}
\newcommand{\bq}{\mathbf q}
\newcommand{\bp}{\mathbf p}
\newcommand{\bs}{\mathbf s}
\newcommand{\bu}{\mathbf u}
\newcommand{\bv}{\mathbf v}
\newcommand{\bh}{\mathbf h}
\newcommand{\bw}{\mathbf w}
\newcommand{\one}{\boldsymbol 1}
\newcommand{\diag}{\operatorname{Diag}}
\newcommand{\blkdiag}{\operatorname{blkdiag}}
\newcommand{\grad}{\operatorname{grad}}
\newcommand{\Hess}{\operatorname{Hess}}
\newcommand{\ii}{\mathrm j}
\newcommand{\R}{\mathbb R}
\newcommand{\C}{\mathbb C}

\def\linspread{0.95}

\begin{document}
\title{A Unified Framework for Efficient Movable Antenna Position Optimization}

\author{Lebin Chen, \IEEEmembership{Student Member,~IEEE,} Ming-Min Zhao,
	\IEEEmembership{Senior Member,~IEEE}, Bin-Bin Wei, and
	Min-Jian Zhao, \IEEEmembership{Member,~IEEE}

	\thanks{L. Chen, M. M. Zhao, and M. J. Zhao are with the College of Information Science and Electronic
		Engineering, Zhejiang University, Hangzhou 310027, China,  the National Key Laboratory of Millimeter-Wave and Terahertz Remote Sensing, Hangzhou 310027, China, and also with the Zhejiang Provincial Key Laboratory of Multi‐Modal Communication Networks and Intelligent Information Processing, Hangzhou 310027, China (e-mail:
		12431101@zju.edu.cn; zmmblack@zju.edu.cn; mjzhao@zju.edu.cn).		}
		
		\thanks{B. B. Wei is with the Institute of System Engineering,
			Tianjin 300161, China (e-mail: weibb.2009@tsinghua.org.cn).}
	
}

\maketitle

\begin{abstract}
Movable antennas (MAs) are a promising technology which enables future wireless networks to adapt their array geometry to different communication and sensing requirements. 
However, MA position optimization is often challenging due to nonconvex objective functions, coupling among antenna positions, and feasible sets with nonsmooth boundaries.
To address these difficulties, this paper develops a unified optimization framework for one-dimensional MA arrays that represents diverse communication and sensing objectives through additive antenna responses, with the Hadamard variable metric (HVM) algorithm as an efficient solver. Specifically, HVM employs the Hadamard parametrization to transform the aperture and minimum-spacing constraints into sphere constraints,  and performs Riemannian gradient descent with a specially constructed Hessian-based metric to update all antenna positions simultaneously.
By exploiting the chain structure of the position mapping and the additive antenna responses, we compute the search direction by solving tridiagonal linear systems and a reduced system
for the response coupling, with only linear complexity in the number of antennas.
We then prove that the entire position sequence converges to a Karush-Kuhn-Tucker (KKT) point of the original problem.
Furthermore, we prove that HVM converges almost surely
to a second-order KKT point under random interior
initialization.
Numerical results in different communication and sensing applications demonstrate improved performance and substantially reduced runtime as compared to successive
convex approximation (SCA), majorization-minimization (MM),
and gradient projection methods.
\end{abstract}

\begin{IEEEkeywords}
Movable antenna (MA), position optimization, Hadamard parametrization, Riemannian optimization, convergence analysis.
\end{IEEEkeywords}

\vspace{-0.2cm}
\section{Introduction}
\label{sec:introduction}
{Antenna arrays are fundamental to modern wireless communication and sensing systems, where their spatial degrees of freedom support beamforming, spatial multiplexing, interference management, and high-resolution sensing~\cite{ZhengMIMO,RATutorial}. Conventional fixed-position antenna (FPA) arrays exploit these capabilities through signal processing over antennas deployed at fixed locations, leaving the array geometry unchanged after deployment. Movable antennas (MAs), also known as fluid antennas (FAs)~\cite{FAreview}, allow antenna positions to be adjusted within a prescribed region, which introduces additional spatial degrees of freedom into wireless communication and sensing systems~\cite{Zhu2024FieldResponse,MATutorial}. 
	Since antenna movement changes the relative phases of propagation paths, appropriately designed positions can alter channel gains, spatial correlations, and interference among wireless links~\cite{RATutorial}.}

Therefore, MA position optimization has been widely studied in communication and sensing systems. For point-to-point multiple-input multiple-output (MIMO) communications, transmit and receive antenna positions are jointly optimized with the transmit covariance matrix to maximize channel capacity~\cite{ma2024}, while wideband designs optimize antenna positions across frequency-selective channels~\cite{Zhu2024WidebandMA}. In multiuser communications, antenna positions are jointly optimized with beamforming for weighted sum-rate maximization and interference management~\cite{Feng2024MAWMMSE,Wang2024}. For coordinated multipoint reception, joint position and beamforming optimization can be reduced to a largest-eigenvalue maximization problem after eliminating the beamformer~\cite{Hu2024MACoMP}. Other applications include nonorthogonal multiple access~\cite{Li2024UplinkNOMA,Zhou2024MANOMA}, secure communications~\cite{Tang2025SecureMIMO}, and wireless computation~\cite{Zhang2024FluidAirComp,Chen2024MEC}, etc. In wireless sensing, MA positions have been optimized for angle estimation~\cite{Ma2024MASensing}, integrated sensing and communication~\cite{chen2025,Lyu2025MAISAC}, and radar ambiguity minimization~\cite{Ambiguity2025}. 
In many of these applications, antenna positions are jointly optimized with beamforming, power allocation, or other signal processing variables. The resulting optimization problems are generally nonconvex, with antenna positions subject to aperture and minimum-spacing constraints.

To handle the joint optimization of antenna positions and other signal processing variables, alternating optimization (AO) is commonly employed to update different groups of variables in turn~\cite{ma2024,Wang2024,Feng2024MAWMMSE,Tang2025SecureMIMO}. Within each position update, successive convex approximation (SCA) can be used to construct convex approximations of the nonconvex objective~\cite{ma2024,Ma2024MultiBeam,Li2024UplinkNOMA,Zhou2024MANOMA}. For multiuser rate maximization, the weighted minimum mean square error (WMMSE) reformulation yields quadratic terms in the antenna responses~\cite{shi2011,Feng2024MAWMMSE}, which can be handled by majorization-minimization (MM)~\cite{Feng2024MAWMMSE,Tang2025SecureMIMO}. Although SCA and MM can exploit second-order information through quadratic surrogate models, they often require repeated solutions of constrained convex subproblems. 
For example, solving a dense convex quadratic program with
$N$ position variables and $O(N)$ linear constraints using
a general interior-point implementation requires
factorizing a linear system involving the objective Hessian
and the constraint matrices, with a standard worst-case complexity of $O(N^{3.5})$\cite{Boyd2004Convex}. This cost can be reduced for specific problem structures, such as the closed-form MM updates obtained under suitably separated antenna movement regions~\cite{Feng2024MAWMMSE}. Auxiliary-variable and penalty methods provide another approach to handling antenna spacing constraints~\cite{jin2026}. Despite incorporating curvature information, standard SCA and MM convergence analyses generally establish only first-order stationarity~\cite{Scutari2017SCA}. In contrast, gradient-based methods use first-order derivatives to update antenna positions~\cite{Hu2025TwoTimescale,Ambiguity2025}, reducing the computational cost per iteration but potentially requiring substantially more iterations, particularly when the objective exhibits large variations in curvature. Population-based algorithms~\cite{Xiao2024,Li2025AirComp2D,Chen2024MEC} avoid derivative computations but require numerous objective evaluations over candidate antenna configurations, often resulting in considerable computational overhead without general stationarity guarantees.

Beyond first-order stationarity, stronger optimality guarantees have been established for several specific MA position optimization problems. A graph-based approach obtains globally optimal antenna configurations over prescribed discrete candidate positions~\cite{Mei2024GraphBased}, while explicit antenna constructions have been developed for null steering~\cite{Nulling2023}. For one-dimensional angle estimation, closed-form optimal antenna positions have been derived~\cite{Ma2024MASensing,chen2025}. Under specific line-of-sight (LoS) channel models, globally optimal solutions have been obtained for antenna position and beamforming design~\cite{chen2025}, while algorithms with almost-sure convergence to locally optimal solutions have been developed for LoS anti-jamming problems~\cite{chen2026lowcomplexity,chen2026localoptimal}. However, these guarantees rely on specific objective structures or restrictions on antenna positions and do not directly extend to general MA position optimization problems.

{For general one-dimensional MA arrays, position optimization remains challenging despite the linear aperture and spacing constraints.} The position-dependent antenna responses generally lead to nonconvex objectives with potentially indefinite curvature. {Moreover, the spacing constraints couple adjacent antenna positions, such that single-antenna AO can converge to points that violate the Karush-Kuhn-Tucker (KKT) conditions of the original position optimization problem.} The feasible set also has a nonsmooth boundary where multiple spacing and endpoint constraints may become active, complicating the construction of feasible search directions and the convergence analysis. {Although incorporating second-order information can improve search directions~\cite{Boyd2004Convex}, conventional approaches often require expensive matrix factorizations or repeated solutions of constrained subproblems.}

{To address these challenges, we develop a unified framework for position optimization of one-dimensional MA arrays under aperture and spacing constraints, together with an efficient Hadamard variable metric (HVM) algorithm.} The main contributions are summarized as follows.

\begin{enumerate}
	
	\item We establish a unified formulation for optimizing
	MA positions within a single array
	or across multiple arrays. By representing the objective functions through additive antenna responses, we derive a common Hessian structure that captures the coupling among antenna positions and across different arrays, which covers a broad class of communication and sensing applications.
	
	\item We propose the HVM algorithm, which employs the Hadamard parametrization~\cite{li2023} to transform the coupled position constraints into sphere constraints and performs Riemannian gradient descent with a specially constructed Hessian-based metric. {By exploiting the chain structure of the position mapping, we compute the search direction by solving tridiagonal linear systems and a reduced system for the response coupling. This avoids factorizing the full KKT system and gives linear complexity in the number of antennas for a fixed response dimension.}
	

	\item We then prove that the entire position sequence generated by HVM converges to a KKT point. Furthermore, by analyzing the local dynamics of the line-search iterations, we establish that HVM converges almost surely to a second-order KKT point under random interior initialization, as stationary points with negative curvature attract only a measure-zero set of initializations~\cite{absil2005,lee2019,musat2025}. 
	
	\item We apply the proposed framework to representative communication and sensing applications, including channel gain maximization, multiuser weighted sum-rate maximization, and radar angular ambiguity minimization. Numerical results demonstrate improved performance with substantially reduced runtime as compared to SCA, MM,
	and gradient projection methods.
	
\end{enumerate}

The remainder of this paper is organized as follows.
Section~\ref{sec:model} presents the system model and
the proposed unified optimization problem formulation. Section~\ref{sec:algorithm} introduces the proposed HVM algorithm, and Section~\ref{sec:convergence} provides the convergence analysis. Section~\ref{sec:cases} presents the applications and numerical results, and conclusions are drawn in Section VI.

\emph{Notation.} Bold lowercase and uppercase letters denote vectors and matrices. 
The sets of real and complex numbers are denoted by
$\R$ and $\C$, respectively.
The notation $\operatorname{int}\mathcal X$ denotes
the interior of the feasible set $\mathcal X$.
The transpose and conjugate transpose are $(\cdot)^T$ and $(\cdot)^H$, while $\Re\{\cdot\}$ and $\Im\{\cdot\}$ denote real and imaginary parts, respectively. The symbol $\ii$ satisfies $\ii^2=-1$. All derivatives with respect to positions or response coordinates are real derivatives. 
The symbols $\grad\varphi(\bz)$ and $\Hess\varphi(\bz)$
denote the Riemannian gradient and Hessian of $\varphi$
at $\bz$, respectively, with respect to the metric
induced by the Euclidean inner product.
For a tangent vector $\bp$ at $\bz$,
$\Hess\varphi(\bz)[\bp]$ is obtained by taking the
directional derivative of the Riemannian gradient
along $\bp$ and then projecting the result onto
the tangent space at $\bz$.
The symbols $\odot$, $\diag$, and $\blkdiag$ denote the componentwise product, a diagonal matrix, and a block diagonal matrix, respectively. 
For real vectors $\mathbf a$ and $\mathbf b$,
$\langle\mathbf a,\mathbf b\rangle=\mathbf a^T\mathbf b$
denotes the Euclidean inner product.
The norm $\|\cdot\|$ is the Euclidean norm for vectors and the spectral norm for matrices, while $\|\cdot\|_\infty$ is the maximum norm for vectors, and $\|\cdot\|_F$ is the Frobenius norm. The notation $\mathcal{CN}(0,v)$ denotes the circularly symmetric complex Gaussian distribution with zero mean and variance $v$, and $\mathbb E$ denotes expectation. For symmetric matrices, $\mathbf A\succeq\mathbf B$ means that $\mathbf A-\mathbf B$ is positive semidefinite. 
The symbols $\mathbf 0$, $\one$, and $\mathbf I$
denote a zero vector or matrix, an all-ones vector,
and an identity matrix, respectively.
Vector inequalities are interpreted componentwise.

\vspace{-0.0cm}
\section{System Model and Unified Problem Formulation}
\label{sec:model}

\subsection{System Model and Feasible Region}
\label{subsec:system-model}
We consider a wireless system with $B$ one-dimensional MA arrays, 
where the $b$th array consists of $N_b$ MAs whose positions are collected in $\bx^{(b)}=[x_1^{(b)},\ldots,x_{N_b}^{(b)}]^T$ and can be continuously adjusted along a line segment of aperture $D_b$.
For example, MA arrays may be deployed at one or both ends of a wireless link~\cite{chen2026lowcomplexity,ma2024}, or across multiple distributed network nodes~\cite{Wei2025CellFreeMA,Zhu2026CellFreeMA}.

The feasible position set of the $b$th array, subject to the aperture $D_b$ and the minimum spacing $d_{i,b}$ between its $i$th and $(i+1)$th antennas, is defined as
\begin{equation}
	\mathcal X_b \!
	=\!
	\left\{\!
	\bx^{(b)} \!  \in \! \mathbb R^{N_b}
	\middle|\!\!
	\begin{array}{l}
		0\le x_1^{(b)}, d_{i,b}\le x_{i+1}^{(b)}-x_i^{(b)},x_{N_b}^{(b)}\le D_b,\\
		\quad\quad \quad i=1,\ldots,N_b-1
	\end{array}\!\!
	\right\},
	\label{eq:chain-domain}
\end{equation}
where the commonly used uniform
spacing constraint is recovered by setting
$d_{i,b}=\lambda/2$ for all $i$ and $b$.
Stacking the position vectors of all $B$ arrays gives
\begin{equation}
	\bx
	=
	\big[
	(\bx^{(1)})^{T},
	\ldots,
	(\bx^{(B)})^{T}
	\big]^{T}
	\in\mathbb R^N,
	\label{globalx}
\end{equation}
where $N=\sum_{b=1}^{B}N_b $.
Since the position constraints of different arrays are independent, the overall feasible set of $\bx$ is given by the Cartesian product of the individual feasible sets $\mathcal X_b$, $1\le b\le B$, as
\begin{equation}
	\mathcal X
	=
	\prod_{b=1}^{B}\mathcal X_b .
	\label{eq:domain}
\end{equation}
{The objective may nevertheless couple antenna positions across arrays. For later use, let $\mathcal I_b$ denote the global indices of array
$b$, so that $\bx_{\mathcal I_b}=\bx^{(b)}$.}
Also, define the cumulative minimum spacing within array $b$ as
\begin{equation}
	s_i^{(b)}
	=
	\sum_{j=1}^{i-1}d_{j,b},
	\label{eq:cumulative-spacing}
\end{equation}
with $s_1^{(b)}=0$,
and define the residual aperture as
\begin{equation}
	W_b
	=
	D_b-s_{N_b}^{(b)}
	=
	D_b-\sum_{j=1}^{N_b-1}d_{j,b}.
	\label{eq}
\end{equation}
Accordingly, $\mathcal X_b$ is nonempty if and only if $W_b\ge0$, with $W_b=0$ corresponding to an FPA array configuration. Hence, only arrays with $W_b>0$ are considered in the subsequent optimization.

\subsection{Unified MA Position Optimization}
\label{subsec:unified-objective}

To characterize how antenna positions affect the optimization objectives, we now consider the field-response channel model widely adopted in MA communications~\cite{Zhu2024FieldResponse}.
Under a finite-path far-field channel model, the channel response of the $i$th antenna in array $b$ can be expressed as
\begin{equation}
	h^{(b)}\bigl(x_i^{(b)}\bigr)
	=
	\sum_{\ell=1}^{L_{p,b}}
	\alpha_{\ell}^{(b)}
	e^{\ii \omega_{\ell,b} x_i^{(b)}},
	\label{eq:field-response}
\end{equation}
where $L_{p,b}$ denotes the number of propagation paths associated
with array $b$, $\alpha_{\ell}^{(b)}$ is the corresponding
position-independent complex coefficient, and
$\omega_{\ell,b}$ is the spatial frequency of the
$\ell$th path projected onto the moving direction of the array 
(e.g., $\omega_{\ell,b}=2\pi\sin\theta_{\ell,b}/\lambda$, where $\theta_{\ell,b}$ denotes the corresponding angle of departure or arrival of the $\ell$th path at array $b$, and $\lambda$ is the carrier wavelength).

The field-response model in \eqref{eq:field-response} shows that the position dependence of each channel coefficient is characterized by a finite sum of complex exponentials. Such responses may enter an optimization objective either through antenna-wise separable terms or through coherent combinations that couple different antenna positions. We illustrate these two cases using a single movable array, i.e., $B=1$, with the array superscript omitted.\footnote{The single-array setting is used only to simplify the notation in the following examples. The unified formulation is defined in terms of the global position vector $\bx$ in \eqref{globalx} and remains applicable to the general case with multiple MA arrays.}

First, let $\bh(\bx)=[h(x_1),\ldots,h(x_N)]^T$ collect the channel vector. For a multiple-input single-output (MISO) or single-input
multiple-output (SIMO) link, eliminating the beamformer or combiner
by maximum ratio transmission (MRT) or maximum ratio combining
(MRC), respectively, reduces rate maximization to channel-gain
maximization~\cite{ma2024,Mei2024GraphBased,MATutorial}, whose objective is
\begin{equation}
		\|\bh(\bx)\|^2=\sum_{n=1}^N|h(x_n)|^2=\sum_{n=1}^{N}\left|	\sum_{\ell=1}^{L_{p}}
		\alpha_{\ell}
		e^{\ii \omega_{\ell} x_n} \right|^2.
	\label{eq:separable-response}
\end{equation}
This objective is antenna-wise separable, with each term depending only on $x_n$. In particular, defining the scalar response $v_n(x_n)=|h(x_n)|^2$ allows the channel gain to be written as $\sum_{n=1}^N v_n(x_n)$. Thus, its equivalent minimization objective is obtained by simply taking the negative of this sum. Similar separable terms arise in more general communication and sensing objectives after beamformers, combiners, or other auxiliary variables are fixed or eliminated, although their coefficients may depend on these variables~\cite{Xiao2024,Wang2024,Feng2024MAWMMSE}.

A different structure arises when the signals contributed by different antennas are coherently combined before their power is evaluated. Consider a multiuser downlink communication system with $K$ users and one data stream per user. Let $\bh_k(\bx)=[h_k(x_1),\ldots,h_k(x_N)]^T$ be the channel vector of user $k$, and let $\bw_j\in\C^N$ be the fixed beamformer for stream $j$, with $w_{n,j}$ denoting its $n$th entry. The effective channel coefficient for data stream $j$
at user $k$ is
\begin{equation}
	S_{k,j}(\bx)
	=
	\bh_k^H(\bx)\bw_j
	=
	\sum_{n=1}^{N}
	w_{n,j}h_k^*(x_n).
	\label{eq:multiuser-response}
\end{equation}
Thus, the corresponding received power can be expanded as
\begin{equation}
	\begin{aligned}
		|S_{k,j}(\bx)|^2
		={}&
		\sum_{n=1}^{N}
		|w_{n,j}|^2 |h_k(x_n)|^2
		\\
		&+
		2\Re\left\{
		\sum_{n<n'}
		w_{n,j} w_{n',j}^*
		h_k(x_{n'}) h_k^*(x_n)
		\right\},
	\end{aligned}
	\label{eq:multiuser-response-square}
\end{equation}
where $|S_{k,k}(\bx)|^2$ gives the desired-signal power, and
$|S_{k,j}(\bx)|^2$ corresponds to multiuser interference when $j\neq k$.
Unlike \eqref{eq:separable-response}, the second term in \eqref{eq:multiuser-response-square} couples pairs of antenna positions. However, these coupling terms arise from the squared magnitude of the effective channel in \eqref{eq:multiuser-response}, which is itself a sum of individual antenna contributions. Thus, the received powers can be expressed as functions of additive antenna responses without explicitly introducing pairwise position-dependent terms.

The preceding examples motivate the following unified
MA position optimization problem:
\begin{equation}
	\min_{\bx\in\mathcal X}\ 
	F(\bx)\triangleq\Psi\!\left(\bu(\bx)\right)
	=\Psi\!\left(\sum_{n=1}^N\bv_n(x_n)\right),
	\label{eq:model-composite}
\end{equation}
where $\mathcal X$ is the feasible position set defined in
\eqref{eq:domain}, $\bv_n(x_n)\in\R^m$ collects the
contributions of antenna $n$ to $m$ real response coordinates,
and $\bu(\bx)$ denotes the aggregate response.
The outer function $\Psi$ maps this aggregate response
to the objective value.
{The response dimension $m$ counts the real-valued
aggregate quantities used to express the objective.
For example, the channel-gain objective in
\eqref{eq:separable-response} admits a scalar
aggregate response with $m=1$,
whereas collecting the real and imaginary parts of
the $K^2$ effective channels in
\eqref{eq:multiuser-response} gives $m=2K^2$.
Thus, $m$ depends on the communication or sensing task
and the chosen response representation.}
We assume that each $\bv_n:\mathcal O_n\to\R^m$
is real analytic on an open interval
$\mathcal O_n\subseteq\R$ containing all feasible values
of $x_n$, and that $\Psi:\mathcal U\to\R$ is real analytic
on an open set $\mathcal U\subseteq\R^m$
containing $\bu(\mathcal X)$.\footnote{Real analyticity is stronger than infinite differentiability and requires the function to admit a locally convergent power-series
	representation. This condition is naturally satisfied by the finite
	sums of complex exponentials induced by finite-path MA field-response
	models. The assumption is used later to prove convergence of the generated sequence of our proposed algorithm and to show that the set of initializations converging to
	strict saddle points has measure zero.} 
These assumptions ensure that $F$ is real analytic on
an open neighborhood of $\mathcal X$.
When additional design variables, such as beamformers,
combiners, covariance matrices, or auxiliary variables,
are involved, they are either eliminated beforehand
or held fixed during each position update.

Although $\mathcal X$ is convex, the unified problem in \eqref{eq:model-composite} presents three challenges. First, the nonlinear antenna responses and the outer function $\Psi$ can make $F$ highly nonconvex, with curvature that varies substantially across antenna positions. Gradient-based methods do not exploit this curvature when computing search directions and may converge slowly, whereas Newton directions are not guaranteed to decrease the objective when the Hessian is indefinite. Second, antenna positions are coupled through both the objective and the minimum-spacing constraints. Consequently, optimizing antennas individually may converge to a coordinate-wise stationary point that does not satisfy the KKT conditions of the original problem. 
Third, the feasible set has a nonsmooth boundary where multiple constraints may become active simultaneously, which can cause projection-based methods to switch repeatedly between different active sets and complicate their convergence analysis.

\section{Hadamard Variable Metric Algorithm}
\label{sec:algorithm}

To address the abovementioned challenges, we develop the HVM algorithm based on the Hadamard parametrization and Riemannian gradient descent with a constructed definite Hessian-based metric. {The Hadamard parametrization transforms the coupled position constraints into smooth sphere constraints, while the metric incorporates the Hessian structure of $F$ into the search direction.} However, directly computing this direction requires solving a large linear system. We overcome this computational difficulty by exploiting the chain structure of the antenna spacing constraints and the additive antenna responses, allowing the search direction to be computed without dense factorization of the full system. 
Another difficulty is that, under this parametrization, a first-order stationary point of the transformed problem need not satisfy the KKT conditions of the original problem \eqref{eq:model-composite}.
For this reason, HVM starts from a strictly feasible configuration and accepts only steps that preserve strict feasibility. 
Since the iterates may still approach the boundary, strict feasibility does not by itself guarantee that their limit satisfies the KKT conditions of the original problem. We later show in Section~\ref{sec:convergence} that the HVM updates exclude such limit points, which ensures the convergence of the entire position sequence to a KKT point of the original problem \eqref{eq:model-composite}.

\subsection{Hadamard Parametrization of Position Constraints}

We first express the aperture and minimum-spacing constraints in terms of nonnegative variables, which can then be mapped onto a sphere using the Hadamard parametrization~\cite{li2023}. For array $b$, define the endpoint and excess spacing gaps as
\begin{equation}
	q_i^{(b)}=
	\begin{cases}
		x_1^{(b)},&i=0,\\
		x_{i+1}^{(b)}-x_i^{(b)}-d_{i,b},&1\le i<N_b,\\
		D_b-x_{N_b}^{(b)},&i=N_b.
	\end{cases}
	\label{eq:gaps}
\end{equation}
Here, $q_0^{(b)}$ and $q_{N_b}^{(b)}$ denote the left
and right endpoint gaps, respectively, while $q_i^{(b)}$, $1\le i<N_b$, represents the spacing in excess of the prescribed minimum $d_{i,b}$. 
Let $\bq^{(b)}=[q_0^{(b)},\ldots,q_{N_b}^{(b)}]^T$ collect the gap variables of array $b$. The constraints in \eqref{eq:chain-domain} are equivalent to $\bq^{(b)}\in\mathcal Q_b$, where
\begin{equation}
	\mathcal Q_b\triangleq
	\left\{
	\bq^{(b)}\in\R^{N_b+1}:
	\bq^{(b)}\ge\mathbf 0,\;
	\one^T\bq^{(b)}=W_b
	\right\}.
	\label{eq:gap-simplex}
\end{equation}
Thus, the feasible set of the $b$th array $\mathcal X_b$ corresponds to an $N_b$ dimensional simplex $\mathcal Q_b$ of $N_b+1$ nonnegative variables.

The antenna positions can be recovered from the gap variables defined in \eqref{eq:gaps}. Specifically, for array $b$, the position of antenna $n$ is given by
$
x_n^{(b)}=s_n^{(b)}+\sum_{i=0}^{n-1}q_i^{(b)},
$
where $s_n^{(b)}$ is the cumulative minimum spacing defined in \eqref{eq:cumulative-spacing}. To express this relation in matrix form, define $\mathbf T_b\in\R^{N_b\times(N_b+1)}$ with entries
\begin{equation}
	(\mathbf T_b)_{ni}=
	\begin{cases}
		1,&0\le i<n,\\
		0,&n\le i\le N_b,
	\end{cases}
	\label{eq:gap-map}
\end{equation}
for $n=1,\ldots,N_b$.
Let $\bs^{(b)}=[s_1^{(b)},\ldots,s_{N_b}^{(b)}]^T$,
$
		\bq=\left[(\bq^{(1)})^T,\ldots,(\bq^{(B)})^T\right]^T
		\in\R^{N+B},$ and $
		\bs=\left[(\bs^{(1)})^T,\ldots,(\bs^{(B)})^T\right]^T
		\in\R^N.
$
With the block-diagonal matrix
$\mathbf T=\blkdiag(\mathbf T_1,\ldots,\mathbf T_B)\in\R^{N\times(N+B)}$,
the antenna positions are recovered as
\begin{equation}
	\bx=\bs+\mathbf T\bq,
	\label{eq:recover}
\end{equation}
which establishes a bijection between the product of gap simplexes $\mathcal Q=\mathcal Q_1\times\cdots\times\mathcal Q_B$ and the original feasible set $\mathcal X$.
Let $\mathcal J_b$ denote the indices of $\bq$ corresponding to array $b$.

We next apply the Hadamard parametrization~\cite{li2023} to represent each gap simplex $\mathcal Q_b$ using a unit sphere. For array $b$, since $\bq^{(b)}\in\mathcal Q_b$, the normalized gaps
$q_i^{(b)}/W_b$ are nonnegative. We thus introduce new coordinates $\bz^{(b)}\in\R^{N_b+1}$
such that $(z_i^{(b)})^2=q_i^{(b)}/W_b$,
$i=0,\ldots,N_b$, which implies $\|\bz^{(b)}\|=1$ because of $\one^T\bq^{(b)}=W_b$.
The original gaps $\bq^{(b)}$ are then expressed in these coordinates
\begin{equation}
	\bq^{(b)}(\bz^{(b)})
	=W_b\bz^{(b)}\odot\bz^{(b)}.
	\label{eq:square}
\end{equation}
Stacking the sphere variables as
$\bz=[(\bz^{(1)})^T,\ldots,(\bz^{(B)})^T]^T\in\R^{N+B}$,
we obtain the product of spheres
$\mathcal M=\prod_{b=1}^B\mathbb S^{N_b}$,
where $\mathbb S^{N_b}$ denotes the unit sphere in $\R^{N_b+1}$. The manifold $\mathcal M$ has dimension $\sum_{b=1}^B N_b=N$. Using \eqref{eq:recover}, the original position optimization problem \eqref{eq:model-composite} is therefore equivalently formulated as
\begin{equation}
	\min_{\bz\in\mathcal M}\ \varphi(\bz)\triangleq F(\bx(\bz)),
	\label{eq:SphereProblem}
\end{equation}
where $\bx(\bz)=\bs+\mathbf T\bq(\bz)$.
This reformulation replaces the coupled aperture and
minimum spacing inequalities in the original problem \eqref{eq:model-composite} with a unit-sphere
constraint for each array.
The feasible set $\mathcal M$ is a smooth manifold, which allows us to apply Riemannian
optimization methods without explicitly identifying
active endpoint or spacing constraints.

At any $\bz\in\mathcal M$, the tangent space is given by
\begin{equation}
	T_\bz\mathcal M=
	\left\{
	\bp\in\R^{N+B}:
	(\bz^{(b)})^T\bp^{(b)}=0,\;
	b=1,\ldots,B
	\right\}.
	\label{eq:sphere-tangent-space}
\end{equation}

From \eqref{eq:recover} and \eqref{eq:square}, the Jacobian of the position mapping $\bx(\bz)$ is given by
\begin{equation}
	\begin{aligned}
		\mathbf E(\bz)
		=\blkdiag(\mathbf E_1,\ldots,\mathbf E_B)
		\in\R^{N\times(N+B)},
	\end{aligned}
	\label{eq:jac-position}
\end{equation}
where
\begin{equation}
	\mathbf E_b
	=2W_b\mathbf T_b\diag(\bz^{(b)}),
	\qquad b=1,\ldots,B.
	\label{eq:jac-position-block}
\end{equation}
For any tangent direction $\bp\in T_\bz\mathcal M$, the vector $\mathbf E(\bz)\bp$ gives the corresponding first-order change in the antenna positions $\bx$. By the chain rule, the Euclidean gradient of $\varphi(\bz)$ is
$\nabla\varphi(\bz)=\mathbf E(\bz)^T\nabla F(\bx(\bz))$, and the Riemannian gradient is obtained by projecting this gradient onto $T_\bz\mathcal M$.
To construct this projection, define
\begin{equation}
	\mathbf V_z=\blkdiag(\bz^{(1)},\ldots,\bz^{(B)})
	\in\R^{(N+B)\times B}.
	\label{eq:sphere-normal-matrix}
\end{equation}
Thus, the orthogonal projector onto $T_\bz\mathcal M$ is then defined as
$\bm\Pi_\bz=\mathbf I-\mathbf V_z\mathbf V_z^T$.
Then, projecting the Euclidean gradient onto $T_\bz\mathcal M$, we obtain the Riemannian gradient
\begin{equation}
	\begin{split}
		\grad\varphi(\bz)
		&=\bm\Pi_\bz\mathbf E(\bz)^T\nabla F(\bx(\bz))=\bz\odot\bm\theta(\bz),
	\end{split}
	\label{eq:lifted-gradient}
\end{equation}
where $\bm\theta(\bz)=[(\bm\theta^{(1)}(\bz))^T,\ldots,
(\bm\theta^{(B)}(\bz))^T]^T$, with
\begin{equation}
		\bm\theta^{(b)}(\bz)=
		2W_b\mathbf T_b^T\nabla_b F(\bx(\bz))-2\bigl[
		\bq^{(b)}(\bz)^T\mathbf T_b^T
		\nabla_b F(\bx(\bz))
		\bigr]\one,
	\label{eq:theta}
\end{equation}
and $\nabla_b F(\bx(\bz))$ denotes the components of the position gradient associated with array $b$. 
The Riemannian gradient in \eqref{eq:lifted-gradient} is defined with respect to the standard metric induced by the Euclidean inner product on $\mathcal M$. Although its negative gives the steepest descent direction under this metric, it does not account for the local curvature of the objective along different tangent directions. We therefore construct a positive definite Hessian-based metric in the next subsection to incorporate this curvature information into the search direction.

We next examine the relationship between stationary points of the transformed problem \eqref{eq:SphereProblem} and KKT points of the original position problem \eqref{eq:model-composite}. 
Since the affine mapping in \eqref{eq:recover} establishes a bijection between $\mathcal Q$ and $\mathcal X$, the KKT conditions of the original position problem can be expressed directly in terms of the gap variables $\bq$. 
Let $\boldsymbol\lambda^{(b)}\ge\mathbf 0$ and $\mu_b\in\R$ denote the Lagrange multipliers associated with the inequality and equality constraints of $\mathcal Q_b$, respectively.
The KKT conditions for each array $b$ are
\begin{equation}
	\left\{
	\begin{aligned}
		\mathbf T_b^T\nabla_b F(\bx(\bz))
		-\mu_b\one-\boldsymbol\lambda^{(b)}&=\mathbf 0,\\
		\bq^{(b)}(\bz)\ge\mathbf 0,\quad
		\one^T\bq^{(b)}(\bz)&=W_b,\\
		\boldsymbol\lambda^{(b)}\ge\mathbf 0,\quad
		\bq^{(b)}(\bz)\odot\boldsymbol\lambda^{(b)}&=\mathbf 0.
	\end{aligned}
	\right.
	\label{eq:kkt-system}
\end{equation}

Multiplying the stationarity equation by $\bq^{(b)}(\bz)^T$ and using complementary slackness yields
\begin{equation}
	\begin{aligned}
		\mu_b&=\frac{\bq^{(b)}(\bz)^T\mathbf T_b^T\nabla_b F(\bx(\bz))}{W_b},\\
		\boldsymbol\lambda^{(b)}&=\frac{\bm\theta^{(b)}(\bz)}{2W_b}.
	\end{aligned}
	\label{eq:kkt-multipliers}
\end{equation}
By \eqref{eq:theta}, we also have
$\bq^{(b)}(\bz)^T\bm\theta^{(b)}(\bz)=0$
for any $\bz\in\mathcal M$. 
Since $\bq^{(b)}(\bz)\ge\mathbf 0$, the condition $\bm\theta(\bz)\ge\mathbf 0$ guarantees both dual feasibility and complementary slackness. Therefore, $\bx(\bz)$ satisfies the KKT conditions of the original problem if and only if $\bm\theta(\bz)\ge\mathbf 0$.

At a stationary point of the transformed problem \eqref{eq:SphereProblem}, $\grad\varphi(\bz)=\bz\odot\bm\theta(\bz)=\mathbf 0$ implies $\theta_i^{(b)}(\bz)=0$ whenever $q_i^{(b)}(\bz)>0$.
However, when a spacing or endpoint constraint is active, i.e., $z_i^{(b)}=0$, the corresponding condition $z_i^{(b)}\theta_i^{(b)}(\bz)=0$ holds regardless of the value of $\theta_i^{(b)}(\bz)$. 
For the original position problem \eqref{eq:model-composite}, however, the KKT conditions additionally require $\theta_i^{(b)}(\bz)\ge0$ at every active constraint. Therefore, a stationary point of the transformed problem \eqref{eq:SphereProblem} does not necessarily satisfy the KKT conditions of the original problem \eqref{eq:model-composite}. 
In Section~\ref{sec:convergence}, we prove that the HVM iterates converge to a point satisfying these nonnegativity conditions and hence the KKT conditions of the original position problem \eqref{eq:model-composite}.

\subsection{Hessian-Based Metric Design}

The negative Riemannian gradient provides a descent direction but does not exploit second-order information, while a Riemannian Newton direction may fail to be a descent direction when the Hessian is indefinite. We therefore construct a positive definite metric based on the Riemannian Hessian to ensure a descent direction.

To this end, we first derive the Riemannian Hessian of $\varphi(\bz)$ by differentiating the projected gradient $\grad\varphi(\bz)=\bm\Pi_\bz\nabla\varphi(\bz)$ along a tangent direction $\bp\in T_\bz\mathcal M$ and projecting the result back onto $T_\bz\mathcal M$. Since both the position mapping $\bx(\bz)$ and the projector $\bm\Pi_\bz$ depend on $\bz$, we obtain
$
\Hess\varphi(\bz)[\bp]
=\bm\Pi_\bz\left[
\mathbf E^T\nabla^2F(\bx)\mathbf E\bp
+\diag(\bm\theta)\bp
\right].
$

We next exploit the additive response representation to characterize the structure of $\nabla^2F(\bx)$.
Accordingly, define the response Jacobian
\begin{equation}
	\mathbf J(\bz)=
	\left[
	\bv_1'(x_1(\bz))\ \cdots\
	\bv_N'(x_N(\bz))
	\right]
	\in\R^{m\times N},
	\label{eq:jac-response}
\end{equation}
and the curvature coefficients
\begin{equation}
	\kappa_n(\bz)=
	\nabla\Psi(\bu(\bx(\bz)))^T
	\bv_n''(x_n(\bz)).
	\label{eq:diagonal-curvature}
\end{equation}
The Hessian of $F$ can then be written as
\begin{equation}
	\nabla^2F(\bx)
	=\diag(\bm\kappa)+
	\mathbf J^T\nabla^2\Psi(\bu)\mathbf J,
	\label{eq:position-hessian}
\end{equation}
where $\bm\kappa=[\kappa_1,\ldots,\kappa_N]^T$.
Substituting this decomposition into the Riemannian Hessian gives
\begin{equation}
	\begin{split}
		\Hess\varphi(\bz)[\bp]
		=\bm\Pi_\bz\bigl[
		&\diag(\bm\theta)\bp
		+\mathbf E^T\diag(\bm\kappa)\mathbf E\bp\\
		&+(\mathbf J\mathbf E)^T
		\nabla^2\Psi(\bu)(\mathbf J\mathbf E)\bp
		\bigr],
	\end{split}
	\label{eq:lifted-hessian}
\end{equation}
where $\diag(\bm\theta)$ accounts for the curvature introduced by the Hadamard parametrization, while $\mathbf E^T\diag(\bm\kappa)\mathbf E$ contains the second-order contributions from individual antenna responses. Since $\mathbf J\mathbf E\in\R^{m\times(N+B)}$, the coupling among antenna positions through $\Psi$ is represented by $(\mathbf J\mathbf E)^T\nabla^2\Psi(\bu)(\mathbf J\mathbf E)$, whose rank is at most $m$. Thus, when $m<N$, the coupling term has rank smaller than the dimension $N$ of $\mathcal M$. This structure is used to construct the Hessian-based metric below.

The Riemannian Hessian in \eqref{eq:lifted-hessian} may be indefinite. Based on its structure, we directly construct the Hessian-based metric used by HVM as
\begin{equation}
	\mathbf M(\bz)
	=\diag(\bm\rho(\bz))
	+\mathbf E(\bz)^T\widehat{\mathbf H}(\bz)\mathbf E(\bz),
	\label{eq:metric-gap}
\end{equation}
where
\begin{align}
	\bm\rho(\bz)
	&=\varepsilon\one+\chi_\varepsilon(\bm\theta(\bz)),
	\label{eq:metric-diagonal}\\
	\widehat{\mathbf H}(\bz)
	&=\diag(\chi_\varepsilon(\bm\kappa(\bz)))
	+\mathbf J(\bz)^T\mathbf P(\bz)\mathbf J(\bz),
	\label{eq:metric-position}\\
	\mathbf P(\bz)
	&=\chi_\varepsilon(\nabla^2\Psi(\bu)).
	\label{eq:response-bound}
\end{align}
For a fixed $\varepsilon>0$, the function $\chi_\varepsilon$ is defined as
\begin{equation}
	\chi_\varepsilon(t)
	=\frac{t+\sqrt{t^2+4\varepsilon^2}}{2},
	\label{eq:chi}
\end{equation}
which is applied componentwise to vectors and through the eigenvalues of symmetric matrices.

In this construction, $\bm\rho$ modifies the diagonal curvature introduced by the Hadamard parametrization, while $\widehat{\mathbf H}$ provides an upper bound for the Hessian of $F$. The following theorem establishes the positive definiteness and real analyticity of $\mathbf M$, together with its strict curvature bound relative to the Riemannian Hessian.

\begin{theorem}
	\label{prop:curvature}
	Suppose that $F$ is real analytic on an open
	neighborhood of $\mathcal X$, and that
	$\widehat{\mathbf H}(\bz)$ is symmetric and real
	analytic on an open neighborhood of $\mathcal M$,
	with
	\begin{equation}
		\begin{aligned}
			\widehat{\mathbf H}(\bz)&\succeq0,\\
			\widehat{\mathbf H}(\bz)
			-\nabla^2F(\bx(\bz))&\succeq0
		\end{aligned}
		\label{eq:curvature-upper-bound}
	\end{equation}
	for all $\bz\in\mathcal M$.
	For any fixed $\varepsilon>0$, define
	$\mathbf M(\bz)$ by \eqref{eq:metric-gap},
	with $\bm\rho(\bz)$ given by
	\eqref{eq:metric-diagonal}.
	Then the following properties hold:
	\begin{enumerate}
		\item The metric $\mathbf M$ is real analytic
		on an open neighborhood of $\mathcal M$ and
		satisfies
		\begin{equation}
			\begin{aligned}
				\mathbf M(\bz)&\succeq\varepsilon\mathbf I,\\
				\bp^T\mathbf M(\bz)\bp
				&\ge
				\langle\bp,\Hess\varphi(\bz)[\bp]\rangle
				+\varepsilon\|\bp\|^2
			\end{aligned}
			\label{eq:metric-properties}
		\end{equation}
		for every $\bz\in\mathcal M$ and
		$\bp\in T_\bz\mathcal M$.
		
		\item Under the analyticity assumptions in
		Section~\ref{subsec:unified-objective},
		the matrix $\mathbf P(\bz)$ defined by
		\eqref{eq:response-bound} satisfies
		$
		\mathbf P(\bz)\succeq0,$ and $
		\mathbf P(\bz)-\nabla^2\Psi(\bu)\succeq0
		$
		for every $\bz\in\mathcal M$, where
		$\bu=\bu(\bx(\bz))$.
		The corresponding matrix
		$\widehat{\mathbf H}(\bz)$ in
		\eqref{eq:metric-position} is symmetric,
		real analytic on an open neighborhood of
		$\mathcal M$, and satisfies
		\eqref{eq:curvature-upper-bound}.
	\end{enumerate}
\end{theorem}

\begin{proof}
	The proof is provided in Supplementary Section S1
	due to space limitations.
\end{proof}

We next derive the search direction and exploit the
structure of $\mathbf M$ to compute it efficiently.

\subsection{Efficient Position Updates}

{The metric $\mathbf M$ in \eqref{eq:metric-gap} defines a descent direction, but directly computing this direction requires solving a large KKT system, which can be expensive for large antenna arrays.} {To reduce this cost, we exploit the chain structure of the position mapping to obtain tridiagonal systems within each array, while handling the response coupling through a reduced linear system.} For a fixed response dimension $m$, this allows the same search direction to be computed with $O(N)$ complexity. We further employ a backtracking line search to ensure sufficient decrease in $F$ while keeping all spacing and endpoint constraints strictly inactive at every finite iteration.

\noindent\textit{1) Descent direction.}
{To obtain a descent direction with the Hessian-based metric, we minimize a quadratic model of $\varphi$ over the tangent space $T_\bz\mathcal M$.} Accordingly, the search direction is defined as
\begin{equation}
	\bp=\underset{\widetilde{\bp}\in T_\bz\mathcal M}{\arg\min}
	\left\{(\mathbf E^T\nabla F(\bx))^T\widetilde{\bp}
	+\tfrac12\widetilde{\bp}^T\mathbf M\widetilde{\bp}\right\}.
	\label{eq:direction}
\end{equation}
Since $\mathbf M\succeq\varepsilon\mathbf I$, the quadratic subproblem is strictly convex and admits a unique solution. Introducing $\bm\nu=[\nu_1,\ldots,\nu_B]^T$ as the Lagrange multipliers for the tangent-space constraints $\mathbf V_z^T\bp=\mathbf 0$, the first-order optimality conditions of \eqref{eq:direction} yield the following KKT linear system:
\begin{equation}
	\begin{bmatrix}
		\mathbf M&\mathbf V_z\\
		\mathbf V_z^T&\mathbf 0
	\end{bmatrix}
	\begin{bmatrix}\bp\\\bm\nu\end{bmatrix}
	=-\begin{bmatrix}\mathbf E^T\nabla F(\bx)\\\mathbf 0\end{bmatrix},
	\label{eq:joint-kkt}
\end{equation}
where eliminating $\bm\nu$ gives
\begin{equation}
	\begin{split}
		\bp={}&-\mathbf M^{-1}\mathbf E^T\nabla F(\bx)\\
		&+\mathbf M^{-1}\mathbf V_z
		(\mathbf V_z^T\mathbf M^{-1}\mathbf V_z)^{-1}\mathbf V_z^T\mathbf M^{-1}\mathbf E^T\nabla F(\bx).
	\end{split}
	\label{eq:direction-closed-form}
\end{equation}
The resulting direction guarantees first-order descent of the original objective in \eqref{eq:model-composite}, since
\begin{equation}
	\nabla F(\bx)^T\mathbf E\bp=-\bp^T\mathbf M\bp,
	\label{eq:descent}
\end{equation}
where $\mathbf M\succeq\varepsilon\mathbf I$, the directional derivative $\nabla F(\bx)^T\mathbf E\bp$ is strictly negative whenever $\bp\ne\mathbf 0$.
Thus, $\mathbf E\bp$ is a descent direction for the original objective $F$.
Although \eqref{eq:direction-closed-form} gives the search direction, directly evaluating it by dense matrix factorization requires $O((N+B)^3)$ operations. By exploiting the structure of $\mathbf M$, we show below that the same direction can be computed with $O(N)$ complexity when the response dimension $m$ is fixed.

\noindent\textit{2) Efficient solution of the KKT system.}
For the construction in \eqref{eq:metric-position},
the metric can be written as
$\mathbf M=\mathbf M_0+
\widetilde{\mathbf U}\widetilde{\mathbf U}^T$, where
\begin{equation}
	\mathbf M_0=\diag(\bm\rho)
	+\mathbf E^T\diag(\chi_\varepsilon(\bm\kappa))\mathbf E
	\label{eq:base-metric}
\end{equation}
is block diagonal across arrays, and
$\widetilde{\mathbf U}\in\R^{(N+B)\times r_c}$ satisfies
\begin{equation}
	\widetilde{\mathbf U}\widetilde{\mathbf U}^T
	=\mathbf E^T\mathbf J^T\mathbf P\mathbf J\mathbf E.
	\label{eq:response-factor}
\end{equation}
Since $\mathbf P\succeq0$, such a factorization always exists. For example, choosing $\widetilde{\mathbf U}=\mathbf E^T\mathbf J^T\mathbf P^{1/2}$ gives $r_c=m$.
By \eqref{eq:jac-position}, $\mathbf E$ is block
diagonal across arrays, thus
the base metric in \eqref{eq:base-metric} has the form
$
\mathbf M_0
=\blkdiag(\mathbf M_{0,1},\ldots,\mathbf M_{0,B}),
$
where
$\mathbf M_{0,b}\in\R^{(N_b+1)\times(N_b+1)}$
is the block associated with array $b$.
Linear systems with $\mathbf M_0$ can therefore be
solved independently for each array.
The remaining response coupling is incorporated
through an $r_c$-dimensional system, as derived below.

For array $b$, substituting
$\mathbf M=\mathbf M_0+
\widetilde{\mathbf U}\widetilde{\mathbf U}^T$
into \eqref{eq:joint-kkt} gives
\begin{equation}
	\begin{aligned}
		\mathbf M_{0,b}\bp^{(b)}+\nu_b\bz^{(b)} &=-\bigl[
		\mathbf E^T\nabla F(\bx)
		+\widetilde{\mathbf U}\widetilde{\mathbf U}^T\bp
		\bigr]_{\mathcal J_b},\\
		(\bz^{(b)})^T\bp^{(b)}&=0,
	\end{aligned}
	\label{eq:array-kkt}
\end{equation}
where eliminating the multiplier in the first equation from \eqref{eq:array-kkt} gives
$\bp^{(b)}=-\mathbf K_b[
\mathbf E^T\nabla F(\bx)
+\widetilde{\mathbf U}\widetilde{\mathbf U}^T\bp
]_{\mathcal J_b}$, where
\begin{equation}
	\mathbf K_b=\mathbf M_{0,b}^{-1}
	-\frac{
		\mathbf M_{0,b}^{-1}\bz^{(b)}
		(\bz^{(b)})^T\mathbf M_{0,b}^{-1}
	}{
		(\bz^{(b)})^T\mathbf M_{0,b}^{-1}\bz^{(b)}
	}.
	\label{eq:base-tangent-solve}
\end{equation}
Since $\mathbf M_{0,b}\succ0$, the denominator is positive,
and $\mathbf K_b$ is symmetric and positive semidefinite.
Once $\bp$ is computed, the multipliers $\nu_b$
can be recovered from
\begin{equation}
	\nu_b=-(\bz^{(b)})^T
	[\mathbf M\bp+\mathbf E^T\nabla F(\bx)]_{\mathcal J_b}.
	\label{eq:multiplier-recovery}
\end{equation}
Let $\mathbf K=\blkdiag(\mathbf K_1,\ldots,\mathbf K_B)$.
After eliminating the multipliers in
\eqref{eq:array-kkt}, stacking the resulting block
equations gives
\begin{equation}
	\bp=-\mathbf K\bigl(
	\mathbf E^T\nabla F(\bx)
	+\widetilde{\mathbf U}\widetilde{\mathbf U}^T\bp
	\bigr),
	\label{eq:stacked-direction}
\end{equation}
where the response coupling term
$\widetilde{\mathbf U}\widetilde{\mathbf U}^T\bp$
still contains the unknown direction.
We therefore introduce
$\mathbf t=-\widetilde{\mathbf U}^T\bp$
and substitute it into \eqref{eq:stacked-direction} as
\begin{equation}
	\begin{aligned}
		(\mathbf I+\widetilde{\mathbf U}^T
		\mathbf K\widetilde{\mathbf U})\mathbf t
		&=\widetilde{\mathbf U}^T
		\mathbf K\mathbf E^T\nabla F(\bx),\\
		\bp&=-\mathbf K\bigl(
		\mathbf E^T\nabla F(\bx)
		-\widetilde{\mathbf U}\mathbf t\bigr),
	\end{aligned}
	\label{eq:fast-direction}
\end{equation}
where the first equation determines the response coupling
through an $r_c$-dimensional system, whose coefficient
matrix is positive definite because $\mathbf K\succeq0$.
In particular, when $r_c=0$, $\bp=-\mathbf K\mathbf E^T\nabla F(\bx)$.

To form the system for $\mathbf t$ and recover $\bp$
in \eqref{eq:fast-direction}, we need the products
of $\mathbf K_b$ with
$[\mathbf E^T\nabla F(\bx)]_{\mathcal J_b}$
and with corresponding columns of
$\widetilde{\mathbf U}$.
By \eqref{eq:base-tangent-solve}, each product
requires solving a linear system with
$\mathbf M_{0,b}$ of the form
$
\mathbf M_{0,b}\mathbf w=\mathbf f,
$
where $\mathbf f\in\R^{N_b+1}$ denotes one of these
known vectors and $\mathbf w\in\R^{N_b+1}$ is the corresponding
solution vector needed to compute the products
involving $\mathbf K_b$ in \eqref{eq:fast-direction}.

To solve $\mathbf M_{0,b}\mathbf w=\mathbf f$
efficiently, we exploit the cumulative-sum structure
of $\mathbf E_b$ in
\eqref{eq:gap-map} and \eqref{eq:jac-position-block}.
We introduce the auxiliary variables
$h_i\triangleq\sum_{j=i+1}^{N_b}
c_j(\mathbf E_b\mathbf w)_j$,
$i=0,\ldots,N_b-1$, where
$c_j=\chi_\varepsilon(\kappa_j)>0$,
and set $h_{N_b}=0$.\footnote{
	Here, $\kappa_j$, $\rho_i$, and $z_i$
	are indexed locally within array $b$.}
Combining the definition of $h_i$ with
\eqref{eq:gap-map}, \eqref{eq:jac-position-block},
and \eqref{eq:base-metric} gives
\begin{equation}
	\mathbf S_b\mathbf h
	=
	\begin{bmatrix}
		\dfrac{2W_bz_0f_0}{\rho_0}\\
		\vdots\\
		\dfrac{2W_bz_{N_b-1}f_{N_b-1}}{\rho_{N_b-1}}
	\end{bmatrix}.
	\label{eq:chain-reduced}
\end{equation}
where $\mathbf h=[h_0,\ldots,h_{N_b-1}]^T$, and the matrix $\mathbf S_b\in\R^{N_b\times N_b}$ is symmetric positive definite, with nonzero entries
\begin{equation}
	\begin{aligned}
		(\mathbf S_b)_{00}
		&=\frac{4W_b^2z_0^2}{\rho_0}
		+\frac{1}{c_1},\\
		(\mathbf S_b)_{ii}
		&=\frac{4W_b^2z_i^2}{\rho_i}
		+\frac{1}{c_i}+\frac{1}{c_{i+1}},\\
		(\mathbf S_b)_{i,i+1}
		&=(\mathbf S_b)_{i+1,i}
		=-\frac{1}{c_{i+1}},
	\end{aligned}
	\label{eq:chain-tridiagonal}
\end{equation}
where the second and third lines apply to
$i=1,\ldots,N_b-1$ and $i=0,\ldots,N_b-2$,
respectively.
Once $\mathbf h$ is obtained, the original
component equations recover $\mathbf w$ as
\begin{equation}
	w_i=
	\begin{cases}
		\displaystyle
		\frac{f_i-2W_bz_ih_i}{\rho_i},
		&i=0,\ldots,N_b-1,\\[6pt]
		\displaystyle
		\frac{f_{N_b}}{\rho_{N_b}},
		&i=N_b.
	\end{cases}
	\label{eq:chain-recovery}
\end{equation}
Stacking the products for
$\mathbf f=[\mathbf E^T\nabla F]_{\mathcal J_b}$
over all arrays gives $\mathbf K\mathbf E^T\nabla F$, and applying the same operation to each column of
$\widetilde{\mathbf U}$ gives
$\mathbf K\widetilde{\mathbf U}$.
The following diagram details the computation of
the KKT solution in \eqref{eq:joint-kkt}.
Starting from $\mathbf h$ for each array and required
right-hand side, it shows how the block solutions
and tangent corrections provide the products needed
to recover $\bp$ and $\bm\nu$, thus we obtain the solution of \eqref{eq:joint-kkt}.
\[
\begin{gathered}
	\mathbf h
	\xrightarrow[\eqref{eq:chain-recovery}]
	{\mathbf f,\bm\rho^{(b)},\bz^{(b)},W_b}
	\mathbf w
	\xrightarrow[\eqref{eq:base-tangent-solve}]
	{\bz^{(b)},\,\mathbf M_{0,b}^{-1}\bz^{(b)}}
	\mathbf K_b\mathbf f
	\\[6pt]
	\begin{array}{@{}c@{\quad}l@{}}
		\Big\Downarrow &
		\begin{subarray}{l}
			\text{Stack over }b=1,\ldots,B\text{ for}\\[2pt]
			\mathbf f=[\mathbf E^T\nabla F]_{\mathcal J_b}
			\text{ or }
			[\widetilde{\mathbf U}]_{\mathcal J_b,\ell},
			\quad \ell=1,\ldots,r_c
		\end{subarray}
	\end{array}
	\\[6pt]
	\{\mathbf K\mathbf E^T\nabla F,\,
	\mathbf K\widetilde{\mathbf U}\}
	\xrightarrow[\eqref{eq:fast-direction}]
	{\widetilde{\mathbf U}}
	\bp
	\xrightarrow[\eqref{eq:multiplier-recovery}]
	{\bz,\,\mathbf M\bp,\,\mathbf E^T\nabla F}
	{
	{(\bp,\bm\nu)}
	}.
\end{gathered}
\]

Since $\mathbf S_b$ is tridiagonal, solving
\eqref{eq:chain-reduced} requires $O(N_b)$ operations.
Computing $\mathbf K\mathbf E^T\nabla F(\bx)$
and $\mathbf K\widetilde{\mathbf U}$ therefore
requires $O(N(1+r_c))$ operations across all arrays.
Moreover, forming the coefficient matrix in
\eqref{eq:fast-direction} requires $O(Nr_c^2)$
operations, and solving the resulting
$r_c$-dimensional system requires $O(r_c^3)$.
Thus, the total complexity
of computing $(\bp,\bm\nu)$ is
$O(N(1+r_c^2)+r_c^3)$.\footnote{For other admissible curvature bounds, or when
the reduced system offers no computational
advantage, \eqref{eq:joint-kkt} should be solved directly.}

\noindent\textit{3) Position update and line search.}
We update the antenna positions through the sphere
coordinates $\bz$.
For the search direction $\bp$ and a trial step size
$\eta>0$, we normalize $\bz^{(b)}+\eta\bp^{(b)}$
to preserve the constraint $\|\bz^{(b)}\|=1$, which gives
\begin{equation}
	\begin{aligned}
		\bz^{(b),+}(\eta)
		&\triangleq\mathcal R_\bz(\eta\bp)^{(b)}=\frac{\bz^{(b)}+\eta\bp^{(b)}}
		{\sqrt{1+\eta^2\|\bp^{(b)}\|^2}}.
	\end{aligned}
	\label{eq:retraction}
\end{equation}
where we choose $\eta$ below to keep all gaps $\bq$ positive
and satisfy the sufficient-decrease condition, i.e., the Armijo rule.
However, this normalization (or retraction
in manifold optimization), does not by itself rule
out zero coordinates in $\bz$, which can lead to
the stationarity issue discussed in Section~III-A.

To keep all gaps $\bq$ positive, we choose $\eta$ so that
the sphere coordinates remain positive before
normalization.
We introduce coefficients $\bm\gamma$ to express
the computed direction as $\bp=\bz\odot\bm\gamma$.
Then $z_i+\eta p_i=z_i(1+\eta\gamma_i)$, so
$1+\eta\gamma_i>0$ preserves the positivity of $z^{+}_i$ whenever
$z_i>0$.
For the computed direction $\bp$ and multipliers
$\bm\nu$, substituting \eqref{eq:metric-gap} and
\eqref{eq:jac-position-block} into the first block
row of \eqref{eq:joint-kkt} gives
\begin{equation}
	\bm\gamma^{(b)}=-\frac{
		2W_b\mathbf T_b^T
		[\nabla F(\bx)+\widehat{\mathbf H}\mathbf E\bp]_{\mathcal I_b}
		+\nu_b\one}{\bm\rho^{(b)}}.
	\label{eq:gamma}
\end{equation}
Here, $\bm\rho^{(b)}=[\bm\rho]_{\mathcal J_b}$,
and division is componentwise.
Using $\bp=\bz\odot\bm\gamma$ in \eqref{eq:retraction} and applying \eqref{eq:square} yields
\begin{equation}
	q_i^+(\eta)=\frac{q_i(1+\eta\gamma_i)^2}
	{1+\eta^2\|\bp^{(b)}\|^2},\qquad i\in\mathcal J_b.
	\label{eq:gap-update}
\end{equation}
The updated gap vector of array $b$,
$\bq^{(b),+}(\eta)\triangleq
[q_i^+(\eta)]_{i\in\mathcal J_b}$,
satisfies $\one^T\bq^{(b),+}(\eta)=W_b$, and the trial positions are $\bx^+(\eta)=\bs+\mathbf T\bq^+(\eta)$.

We use Armijo backtracking to select a common step
size for all arrays, with an additional condition
to keep all gap variables $\bq$ strictly positive.
Let $\beta\in(0,1)$ be the backtracking factor and
$\sigma\in(0,1/2)$ the sufficient-decrease parameter.
Starting from $\eta=1$, we reduce
$\eta\leftarrow\beta\eta$ until both
\begin{equation}
	1+\eta\gamma_i>0,\qquad i=1,\ldots,N+B,
	\label{eq:support}
\end{equation}
and
\begin{equation}
	F(\bx^+(\eta))
	\le F(\bx)-\sigma\eta\bp^T\mathbf M\bp
	\label{eq:armijo}
\end{equation}
hold.
For $\bq>\mathbf0$, \eqref{eq:support} guarantees
$\bq^+(\eta)>\mathbf0$, while \eqref{eq:armijo}
ensures sufficient decrease in $F$.

\noindent\textit{4) Stopping criterion and computational complexity.}
To form a stopping criterion for the proposed algorithm, we use the KKT residual, as given by 
\begin{equation}
	\mathcal G(\bx(\bz))=\max_{\mathbf y\in\mathcal X}
	\nabla F(\bx(\bz))^T(\bx(\bz)-\mathbf y),
	\label{eq:residual}
\end{equation}
which is nonnegative and vanishes if and only if $\bx(\bz)$ is a KKT point. The KKT residual can be computed from
$\bm\theta$ defined in \eqref{eq:theta} as
\begin{equation}
	\mathcal G(\bx(\bz))=-\frac12\sum_{b=1}^B
	\min_{0\le i\le N_b}\theta_i^{(b)}(\bz).
	\label{eq:residual-gaps}
\end{equation}

\begin{algorithm}[tb]
	\caption{Hadamard Variable Metric (HVM) Algorithm}
	\label{alg:joint}
	{\raggedright
		\textbf{Input:} Objective $F$ and curvature-bound construction;
		$\varepsilon>0$, $\beta\in(0,1)$, $\sigma\in(0,1/2)$;
		initial gaps $\bq^0\in\mathcal Q$ with $\bq^0>\mathbf 0$;

		tolerance $\varepsilon_{\mathrm{tol}}>0$
		and maximum iteration count $k_{\max}$.
		\par\textbf{Initialize:} Set $k\leftarrow0$,
		$\bq\leftarrow\bq^0$,
		$z_i^{(b)}=\sqrt{q_i^{(b)}/W_b}$,
		and $\bx=\bs+\mathbf T\bq$.\par}
	\begin{algorithmic}[1]
		\WHILE{$\mathcal G(\bx)>\varepsilon_{\mathrm{tol}}$ and $k<k_{\max}$}
		\STATE {Compute $\bp$ by solving \eqref{eq:joint-kkt},
		using the structured solution in
		\eqref{eq:base-tangent-solve}-\eqref{eq:chain-recovery}
		when the construction in \eqref{eq:metric-position}
		is used and the reduced system is smaller.}
		\STATE Compute $\bm\nu$ and $\bm\gamma$
		using \eqref{eq:multiplier-recovery} and \eqref{eq:gamma}.
		\STATE Set $\eta\leftarrow1$.
		\STATE Reduce $\eta\leftarrow\beta\eta$ until
		\eqref{eq:support} and \eqref{eq:armijo} hold.
		\STATE Update $\bq$ by \eqref{eq:gap-update}.
		\STATE Set $z_i^{(b)}=\sqrt{q_i^{(b)}/W_b}$
		and $\bx=\bs+\mathbf T\bq$.
		\STATE Set $k\leftarrow k+1$.
		\ENDWHILE
		\STATE \textbf{return} $\bx$, $\mathcal G(\bx)$.
	\end{algorithmic}
\end{algorithm}

The detailed steps of the proposed HVM algorithm are
summarized in Algorithm~\ref{alg:joint}. 
For the construction in \eqref{eq:metric-position},
choosing
$\widetilde{\mathbf U}
=\mathbf E^T\mathbf J^T\mathbf P^{1/2}$
gives $r_c=m$.
Let $k$ denote the number of iterations and
$\ell$ the number of objective evaluations during
line search.
Thus, for a fixed response dimension $m$,  the overall
computational complexity of HVM is
$O\!\left(k\bigl[N(1+m^2)+m^3\bigr]+\ell N\right)$.

\begin{remark}
	The response dimension $m$ need not be smaller than
	the number of antenna positions $N$.
	More generally, any objective $F$ that is real
	analytic near $\mathcal X$ admits the representation
	$\bv_n(x_n)=\mathbf e_nx_n$ and $\Psi(\bu)=F(\bu)$,
	where $\mathbf e_n$ is the $n$th standard basis
	vector in $\R^N$.
	This gives $\bu(\bx)=\bx$ and $m=N$.
	The representation retains all position coordinates
	and therefore provides no dimensional reduction
	by itself.
	The framework remains applicable, but this
	representation alone does not guarantee
	$O(N)$ computational complexity.
\end{remark}

\section{Convergence Analysis}
\label{sec:convergence}

As discussed in Section~\ref{sec:algorithm},
a stationary point of the transformed problem
\eqref{eq:SphereProblem} may violate the KKT conditions
of the original problem \eqref{eq:model-composite}
at active constraints. In this section, using the analytic metric and strict curvature bound
in Theorem~\ref{prop:curvature}, we prove that,
from any strictly feasible initialization, the entire position sequence generated by HVM converges
to a KKT point of the original problem \eqref{eq:model-composite}.
We further show that, under random interior initialization, the limit satisfies the second-order KKT conditions almost surely. 

\subsection{Convergence to KKT Points}
The following theorem establishes convergence of HVM
to a KKT point of the original problem \eqref{eq:model-composite} from any strictly feasible initialization.

\begin{theorem}
	\label{thm:kkt}
	Suppose that $W_b>0$ for every optimized array,
	and that $F$ and $\widehat{\mathbf H}$ satisfy
	the assumptions of Theorem~\ref{prop:curvature}.
	For $k=0,1,\ldots$, let $\bz^k$ and $\bx^k=\bx(\bz^k)$
	denote the sphere coordinates and corresponding antenna
	positions at iteration $k$, respectively.
	Consider the iterates $\{(\bz^k,\bx^k)\}$ generated
	by Algorithm~\ref{alg:joint} using the metric
	\eqref{eq:metric-gap}, with fixed parameters
	$\varepsilon>0$, $\beta\in(0,1)$, and
	$\sigma\in(0,1/2)$, exact search directions and
	objective values, and without the finite stopping criteria.
	For any strictly feasible initial point,
	the iterates are well defined and satisfy:
	\begin{enumerate}
		\item All gaps remain positive at every finite
		iteration, and
		$F(\bx^{k+1})\le F(\bx^k)$ for all $k\ge0$,
		with strict inequality whenever $\bp^k\ne\mathbf0$.
		
		\item The sphere sequence has finite length, i.e., 
		$
		\sum_{k=0}^{\infty}
		\|\bz^{k+1}-\bz^k\|<\infty,
		$
		and the entire position sequence converges to
		a KKT point of \eqref{eq:model-composite}.
		
		\item The unit step $\eta=1$ is accepted
		at every sufficiently large iteration.
	\end{enumerate}
\end{theorem}

\begin{proof}
	The proof is provided in Supplementary Section S2
	due to space limitations.
\end{proof}

\subsection{Convergence to Second-Order KKT Points}

We now establish almost-sure convergence to a second-order KKT point under random interior initialization, which strengthens the first-order result of Theorem~\ref{thm:kkt} through the negative curvature along the active face.

For each array $b$, the changes in the gap variables $\bq^{(b)}$ along a position direction $\mathbf d^{(b)}\in\R^{N_b}$ are given by $\mathbf G_b\mathbf d^{(b)}$, where $\mathbf G_b\in\R^{(N_b+1)\times N_b}$ is defined as
\begin{equation}
	\bigl(\mathbf G_b\mathbf d^{(b)}\bigr)_i=
	\begin{cases}
		d_1^{(b)},&i=0,\\
		d_{i+1}^{(b)}-d_i^{(b)},&1\le i<N_b,\\
		-d_{N_b}^{(b)},&i=N_b.
	\end{cases}
	\label{eq:gap-difference-map}
\end{equation}
At a feasible point $\bx^\star$ with corresponding gaps $\bq^{(b),\star}$, define
\begin{equation}
	\begin{split}
		\mathcal D(\bx^\star)
		=\bigl\{\mathbf d\in\R^N:\;&
		(\mathbf G_b\mathbf d^{(b)})_i=0
		\ \text{whenever}\\
		&q_i^{(b),\star}=0,\quad b=1,\ldots,B\bigr\},
	\end{split}
	\label{eq:critical-subspace}
\end{equation}
which is the tangent space of the active face of $\mathcal X$ at $\bx^\star$.
Under the affine mapping $\bx=\bs+\mathbf T\bq$ in
\eqref{eq:recover}, the second-order KKT condition
in~\cite{li2023} takes the following form in the
antenna position variable $\bx$.

\begin{definition}
	\label{def:second-order-kkt}
	A feasible point $\bx^\star$ is a second-order KKT point
	if it satisfies~\eqref{eq:kkt-system}
	for some multipliers and
	\begin{equation}
		\mathbf d^T\nabla^2F(\bx^\star)\mathbf d\ge0
		\quad\text{for every }\mathbf d\in\mathcal D(\bx^\star).
		\label{eq:second-order-condition}
	\end{equation}
\end{definition}

Since all position constraints in $\mathcal X$ are affine, the Hessian of
the Lagrangian of the original problem \eqref{eq:model-composite} is $\nabla^2F(\bx^\star)$.
The following theorem strengthens Theorem~\ref{thm:kkt}
under this definition.

\begin{theorem}
	\label{thm:saddle}
	Suppose that the assumptions and algorithmic settings
	of Theorem~\ref{thm:kkt} hold.
	Let $\bx^0$ be sampled from a probability distribution
	on $\operatorname{int}\mathcal X$ with a density
	with respect to $N$-dimensional Lebesgue measure.
	Then the entire position sequence $\{\bx^k\}$
	converges almost surely to a second-order KKT point
	of \eqref{eq:model-composite} in the sense of
	Definition~\ref{def:second-order-kkt}.
\end{theorem}

\begin{proof}
	The proof is provided in Supplementary Section S3
	due to space limitations.
\end{proof}

Theorem~\ref{thm:saddle} shows that randomly choosing the
initial antenna positions in the feasible interior is
sufficient for HVM to converge to a second-order KKT point
with probability one, which prevents HVM from converging to certain saddle points
even when the first-order KKT conditions are satisfied.

\section{Representative Communication and Sensing Applications}
\label{sec:cases}

This section applies the proposed framework and HVM algorithm to communication and sensing problems, including channel gain maximization, multiuser weighted sum-rate maximization, and radar angular ambiguity minimization.\footnote{We have also evaluated HVM with multiple
	movable arrays ($B>1$). The corresponding results
	are omitted due to the page limit for the initial
	submission.} Numerical results show that HVM achieves improved objective values over existing methods while substantially reducing the runtime.

\subsection{Channel Gain Maximization}
\label{subsec:channel-gain}

Consider a point-to-point MISO or SIMO link between an MA array consisting of $N$ antennas and a fixed single-antenna terminal, where the MA array serves as the transmitter or receiver, respectively. Since only one MA array is considered ($B=1$), the array superscript is omitted. Following the finite-path far-field channel model in \eqref{eq:field-response}, the channel coefficient corresponding to the $n$th MA is given by
\begin{equation}
	h_n(x_n)=\sum_{\ell=1}^{L_p}
	\alpha_\ell e^{\ii\omega_\ell x_n},
	\label{eq:case1-channel}
\end{equation}
where  $L_p$ denotes the number of propagation paths, and $\alpha_\ell$ and $\omega_\ell$ denote the complex path gain and spatial frequency of the $\ell$th path, respectively. 
Let $\bh(\bx)=[h_1(x_1),\ldots,h_N(x_N)]^T$ denote the channel vector of the MA array. With transmit power $P_{\rm tx}$ and noise variance $\sigma_{\rm n}^2$, the signal-to-noise ratio (SNR) is defined as $P_{\rm tx}/\sigma_{\rm n}^2$. Under MRT for MISO transmission or MRC for SIMO reception, the achievable rate is given by~\cite{ma2024}
\begin{equation}
	R(\bx)=\log_2\!\left(1+P_{\rm tx}\|\bh(\bx)\|^2/\sigma_{\rm n}^2 \right),
	\label{eq:case1-rate}
\end{equation}
where maximizing $R(\bx)$ is equivalent to maximizing the channel gain $\|\bh(\bx)\|^2$. Accordingly, the MA position optimization problem can be formulated as
\begin{equation}
	\begin{aligned}
		\underset{\bx\in\mathbb R^N}{\operatorname{min}}
		\quad & F(\bx)=-\sum_{n=1}^{N}|h_n(x_n)|^2\\
		\operatorname{s.t.}\quad
		&x_1\ge 0,\quad x_N\le D,\\
		&x_{n+1}-x_n\ge d,\quad n=1,\ldots,N-1,
	\end{aligned}
	\label{eq:case1-problem}
\end{equation}
where $D$ denotes the array aperture and $d$ is the minimum antenna spacing. We assume $W=D-(N-1)d>0$, and $W$ is the residual aperture available for antenna position adjustment.

To express \eqref{eq:case1-problem} in the unified form \eqref{eq:model-composite}, we choose the scalar response $v_n(x_n)=-|h_n(x_n)|^2$ and the outer function $\Psi(u)=u$, with $m=1$. As shown in \eqref{eq:separable-response}, the channel gain is antenna-wise separable and real analytic in the antenna positions. The first and second order derivatives of $v_n(x_n)$ are given by
$
	v_n'(x_n)
	=-2\Re\{h_n^*(x_n)h_n'(x_n)\},
$
and
$
		v_n''(x_n)=-2(
		|h_n'(x_n)|^2+\Re\{h_n^*(x_n)h_n''(x_n)\})
$, respectively.
Since $\Psi(u)=u$, we have $\nabla^2\Psi=0$ and can set $\mathbf P=\mathbf 0$, yielding $\kappa_n=v_n''(x_n)$.
Hence, the Hessian upper bound in \eqref{eq:metric-position} reduces to
\begin{equation}
	\widehat{\mathbf H}
	=\diag_n\{\chi_\varepsilon(v_n''(x_n))\}.
	\label{eq:case1-metric}
\end{equation}
Consequently, the overall computational complexity of HVM is $O(NL_p)$.

In the simulations, we set $d=\lambda/2$ and $L_p=4$. The path gains are independently generated as $\alpha_\ell\sim\mathcal{CN}(0,1/L_p)$, while the path angles $\theta_\ell$ are uniformly distributed over $[-\pi/2,\pi/2]$, with spatial frequencies $\omega_\ell=(2\pi/\lambda)\sin\theta_\ell$. The SNR is set to $0$~dB, and the achievable rates are averaged over $1000$ independent channel realizations.
We compare HVM with the SCA method~\cite{ma2024} and the penalty method~\cite{jin2026}, both adapted to the one-dimensional MA configuration. Two fixed-position uniform linear arrays (ULAs)~\cite{chen2025} are also considered as benchmarks, i.e., ULAH with half-wavelength spacing and ULAF with inter-antenna spacing $D/(N-1)$. For HVM, we set $\varepsilon=1$, $\beta=0.5$, and $\sigma=0.1$. The stopping tolerances are $10^{-7}$ for the normalized KKT residual and $10^{-9}$ for feasibility, with a maximum of $12000$ iterations per run.

\begin{figure}[t]
 \centering
 \includegraphics[width=\columnwidth]{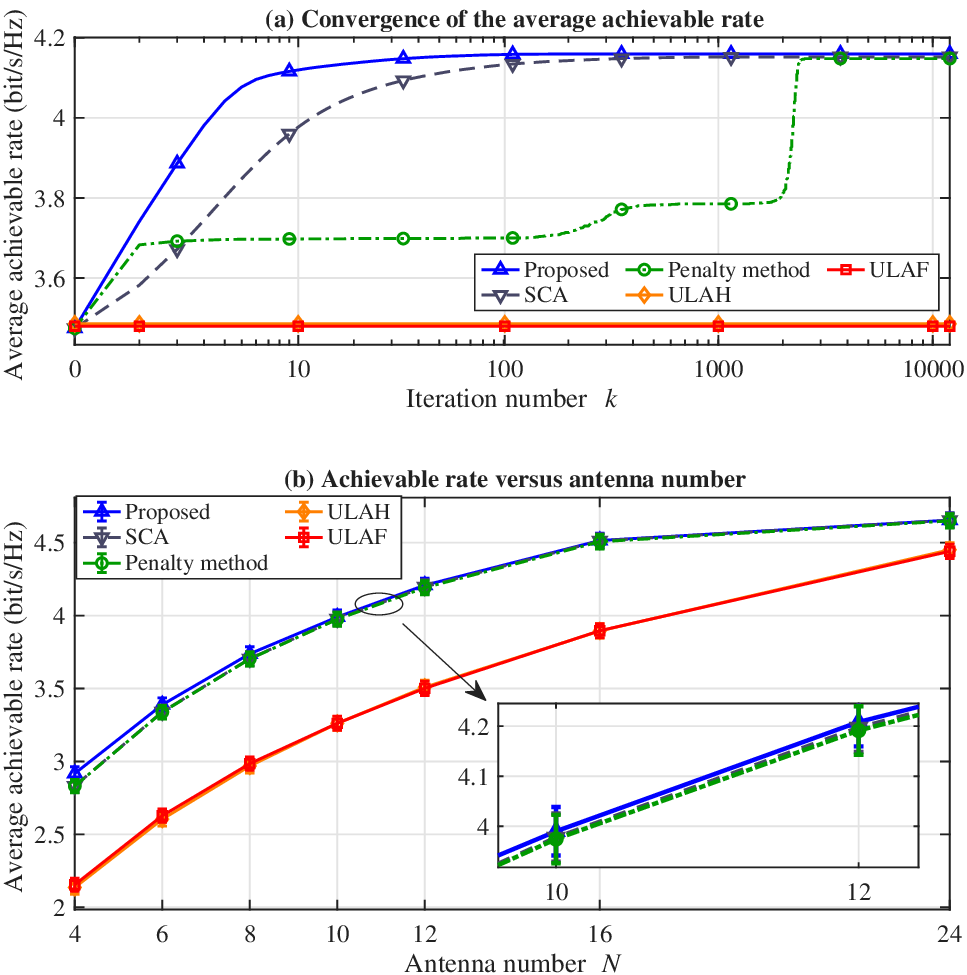}
 \caption{Average achievable rate versus (a) iteration number and (b) antenna number for channel gain maximization.}
 \label{fig:case1-channel-rate}\vspace{-0.2cm}
\end{figure}

Fig.~\ref{fig:case1-channel-rate} (a) shows the average achievable rate versus the number of iterations for $N=12$ and $W=6\lambda$. As shown, HVM converges in fewer iterations than the SCA and penalty methods while achieving a slightly higher average achievable rate. Fig.~\ref{fig:case1-channel-rate} (b) presents the average achievable rate for different numbers of antennas under a fixed aperture $D=12\lambda$. All three optimization methods outperform the fixed-position ULAs, with HVM generally achieving slightly better performance than the other two methods. However, the performance gains over ULAH and ULAF diminish as $N$ increases, since the residual aperture $W=D-(N-1)d$ decreases, leaving less space for antenna position adjustment.
Table~\ref{tab:case1-runtime} reports the average runtime for different numbers of antennas with $W=6\lambda$, based on $1000$ independent channel realizations. It is seen that HVM achieves the lowest runtime for all tested values of $N$. In particular, for $N=64$, HVM is approximately $3.1$ and $16.8$ times faster than the SCA and penalty methods, respectively.

\begin{table}[t]
 \centering
 \caption{Average solver runtime (ms) for channel gain maximization.}
 \label{tab:case1-runtime}
  \scriptsize
 \setlength{\tabcolsep}{5pt}
 \begin{tabular}{rccc}
  \toprule
  $N$ & Proposed & SCA & Penalty\\
  \midrule
  4  & 1.368  & 13.014  & 35.602   \\
  8  & 2.525  & 22.537  & 114.936  \\
  16 & 6.396  & 43.545  & 253.218  \\
  32 & 19.122 & 87.916  & 497.486  \\
  64 & 61.550 & 191.022 & 1032.442 \\
  \bottomrule
 \end{tabular} \vspace{-0.2cm}
\end{table}

\vspace{-0.0cm}
\subsection{Multiuser Weighted Sum-Rate Maximization}
\label{subsec:wmmse-multiuser}

Consider a multiuser MISO downlink where a base station (BS) equipped with an MA array consisting of $N$ antennas serves $K$ single-antenna users. Since only the BS array is movable, we have $B=1$ and omit the array superscript. Let $\mathbf W=[\bw_1,\ldots,\bw_K]\in\C^{N\times K}$ denote the transmit beamforming matrix, where $\bw_j$ is the beamforming vector for user $j$. Denote by $h_k(x_n)$ the channel coefficient between the $n$th BS antenna and user $k$. The effective channel coefficient for data stream $j$
at user $k$ is
\begin{equation}
	S_{k,j}(\bx)=\sum_{n=1}^{N}w_{n,j}h_k^*(x_n),
	\label{eq:case2-output}
\end{equation}
where $w_{n,j}$ is the $n$th entry of $\bw_j$.
Assume independent data symbols $s_j\sim\mathcal{CN}(0,1)$ and receiver noise $n_k\sim\mathcal{CN}(0,\sigma_k^2)$, where $\sigma_k^2$ denotes the noise variance at user $k$. The received signal at user $k$ is $y_k=\sum_{j=1}^K S_{k,j}(\bx)s_j+n_k$. Therefore, the weighted sum rate is expressed as
\begin{equation}
	R_{\rm sum}(\bx,\mathbf W)=\sum_{k=1}^{K}\mu_k
	\log_2\!\left(1+
	\frac{|S_{k,k}(\bx)|^2}
	{\sum_{j\ne k}|S_{k,j}(\bx)|^2+\sigma_k^2}\right),
	\label{eq:case2-weighted-rate}
\end{equation}
where $\mu_k\ge 0$ denotes the rate weight assigned to user $k$. The joint antenna position and transmit beamforming optimization problem can be formulated as~\cite{Feng2024MAWMMSE}
\begin{equation}
	\begin{aligned}
		\underset{\bx,\mathbf W}{\operatorname{max}}\quad&
		R_{\rm sum}(\bx,\mathbf W)\\
		\operatorname{s.t.}\quad&
		\bx\in\mathcal X,\sum_{j=1}^{K}\|\bw_j\|^2\le P_{\rm tx},
	\end{aligned}
	\label{eq:case2-problem}
\end{equation}
where $\mathcal X$ is the feasible position set defined in Section~II with aperture $D$ and minimum spacing $d$, and $P_{\rm tx}$ denotes the total transmit power budget.

To handle the joint optimization problem in \eqref{eq:case2-problem}, we adopt the WMMSE reformulation~\cite{shi2011,Feng2024MAWMMSE}, which allows alternating updates of the transmit beamformers, receive equalizers, MSE weights, and antenna positions. Let $\zeta_k\in\C$ denote the receive equalizer for user $k$. With the estimate $\hat{s}_k=\zeta_k^*y_k$, the corresponding mean square error (MSE) is given by
$
		e_k=|\zeta_k|^2(
		\sum_{j=1}^{K}|S_{k,j}(\bx)|^2+\sigma_k^2
		)-2\Re\{\zeta_k^*S_{k,k}(\bx)\}+1.
$
Introducing an auxiliary MSE weight $\tau_k>0$ for each user, the WMMSE objective is $\sum_{k=1}^K\mu_k(\tau_ke_k-\ln\tau_k)$. With the beamformers, receive equalizers, and MSE weights fixed, the resulting position optimization objective is
\begin{equation}
	\begin{split}
		F(\bx)={}&
		\sum_{k=1}^{K}\sum_{j=1}^{K}
		\mu_k\tau_k|\zeta_k|^2
		|S_{k,j}(\bx)|^2\\
		&-2\Re\left\{
		\sum_{k=1}^{K}
		\mu_k\tau_k\zeta_k^*S_{k,k}(\bx)
		\right\}+C,
	\end{split}
	\label{eq:wmmse-mapping}
\end{equation}
where $C$ collects all terms independent of $\bx$.

To express the position objective in \eqref{eq:wmmse-mapping} using the unified model \eqref{eq:model-composite}, we collect the real and imaginary parts of the $K^2$ effective channels into an aggregate response $\bu(\bx)\in\R^{2K^2}$, giving $m=2K^2$. Specifically, let $q(k,j)=(k-1)K+j$ and define the corresponding entries of $\bv_n(x_n)$ as
\begin{equation}
	\begin{aligned}
		[\bv_n(x_n)]_{2q(k,j)-1}
		&=\Re\{w_{n,j}h_k^*(x_n)\},\\
		[\bv_n(x_n)]_{2q(k,j)}
		&=\Im\{w_{n,j}h_k^*(x_n)\}.
	\end{aligned}
\end{equation}
It follows that $S_{k,j}(\bx)=u_{2q(k,j)-1}+\ii u_{2q(k,j)}$. Substituting this expression into \eqref{eq:wmmse-mapping}, we obtain $F(\bx)=\Psi(\bu(\bx))$, where the outer function is given by
\begin{equation}
	\begin{split}
		&\Psi(\bu)=
		\sum_{k=1}^{K}\sum_{j=1}^{K}
		\mu_k\tau_k|\zeta_k|^2
		\bigl(u_{2q(k,j)-1}^2+u_{2q(k,j)}^2\bigr)\\
		&-2\sum_{k=1}^{K}\mu_k\tau_k\Re\!
		\left\{\zeta_k^*
		\bigl(u_{2q(k,k)-1}+\ii u_{2q(k,k)}\bigr)\right\}+C.
	\end{split}
	\label{eq:case2-quadratic-response}
\end{equation}
The first term is quadratic in $\bu$, while the second term is linear. Thus, $\Psi$ is a quadratic function with a constant diagonal Hessian $\nabla^2\Psi$, whose two diagonal entries associated with each $(k,j)$ are both $2\mu_k\tau_k|\zeta_k|^2$. Since $\mu_k\geq0$ and $\tau_k>0$, we can choose $\mathbf P=\nabla^2\Psi\succeq0$. The individual response curvature is then given by $\kappa_n=\nabla\Psi(\bu)^T\bv_n''(x_n)$.
With $m=2K^2$, for a fixed number of propagation paths per user, the total complexity of the position optimization is $O(NK^4+K^6)$. The convergence guarantees in Section~\ref{sec:convergence} apply to the position subproblem with the WMMSE variables fixed, while the numerical experiments below evaluate the complete alternating WMMSE procedure.

The simulations consider four transmit paths and four receive paths per user. The path coefficient matrix $\bm\Sigma_k\in\C^{4\times4}$ has independent entries distributed as $\mathcal{CN}(0,1/16)$. The channel coefficient between the $n$th BS antenna and user $k$ is given by
$
	h_k(x_n)=\sum_{p=1}^{4}
	(\sum_{q=1}^{4}[\bm\Sigma_k]_{pq})
	e^{-\ii\omega_{p,k}x_n},
$
where $\omega_{p,k}=(2\pi/\lambda)\sin\theta^t_{p,k}\cos\phi^t_{p,k}$, with the transmit-side elevation and azimuth angles independently and uniformly distributed over $[0,\pi]$. We set the minimum antenna spacing to $d=\lambda/2$, the user weights to $\mu_k=1$, and the noise variance to $\sigma_k^2=\sigma_{\rm n}^2$ for all users. The transmit SNR $P_{\rm tx}/\sigma_{\rm n}^2$ is set to $0$~dB. Unless otherwise specified, the rate results are averaged over $1000$ independent channel realizations with $K=4$. The initial normalized gaps are sampled uniformly from the simplex, and HVM uses $\varepsilon=1$, $\beta=0.5$, and $\sigma=0.1$.
We compare HVM with the cyclic MM method in~\cite{Feng2024MAWMMSE}, adapted to the one-dimensional MA configuration. Both algorithms use the same beamforming and WMMSE auxiliary-variable updates, which are also employed for the fixed-position ULAH and ULAF benchmarks. The outer iterations terminate when the normalized rate change falls below $10^{-5}$ for two consecutive iterations, subject to a maximum of $5000$ iterations.

\begin{figure}[t]
 \centering
 \includegraphics[width=\columnwidth]{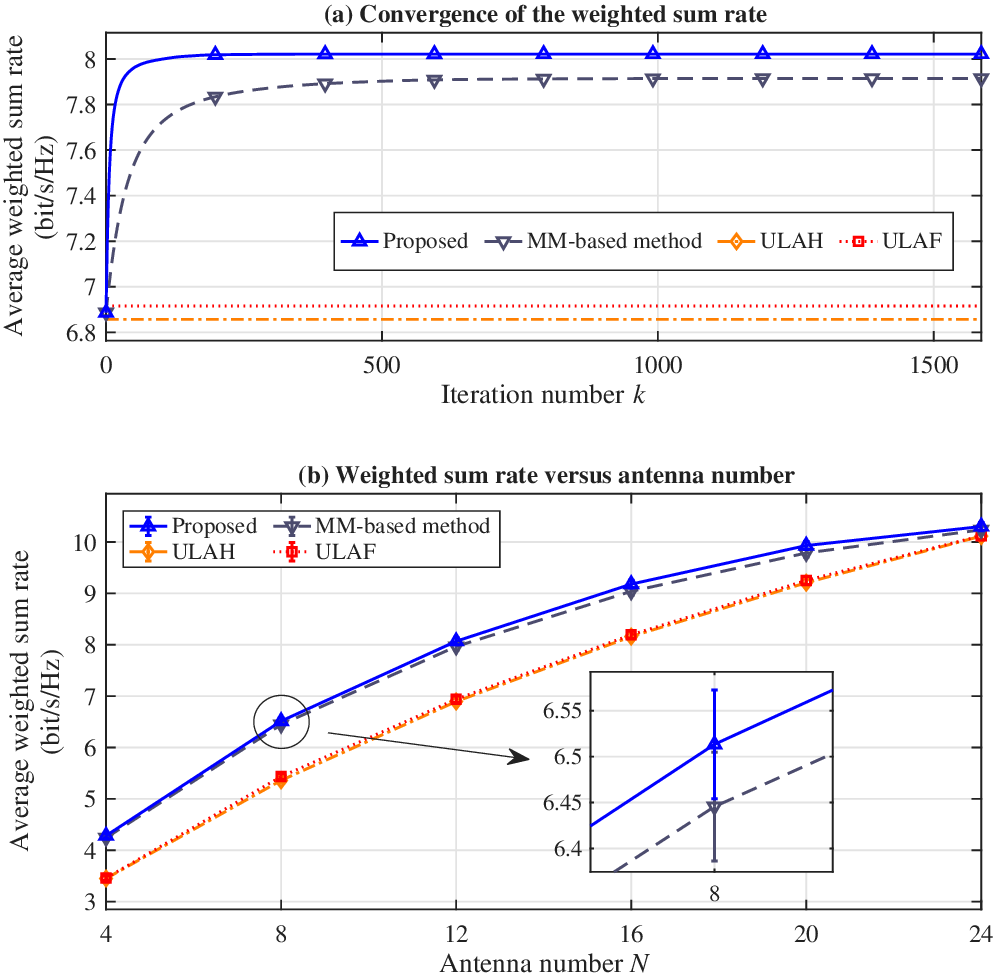}
 \caption{Average weighted sum rate versus (a) outer iteration number and (b) antenna number for multiuser transmission.}
 \label{fig:case2-weighted-sum-rate} \vspace{-0.2cm}
\end{figure}

Fig.~\ref{fig:case2-weighted-sum-rate} (a) shows the average weighted sum rate versus the number of outer iterations for $N=12$ and $W=6\lambda$. It is observed that HVM increases the sum rate faster than MM and achieves a slightly higher final average rate. Both algorithms outperform the fixed-position ULAs. Fig.~\ref{fig:case2-weighted-sum-rate} (b) presents the average weighted sum rate for different numbers of antennas under a fixed aperture $D=12\lambda$. HVM generally achieves higher sum rate than MM. The performance gains over the fixed arrays decrease as $N$ increases, since the residual aperture $W=D-(N-1)d$ becomes smaller.
Table~\ref{tab:case2-runtime} reports the average runtime of the complete WMMSE procedure for different combinations of $N$ and $K$, with $W=6\lambda$ and fixed total transmit power. The results are averaged over $1000$ channel realizations. HVM requires less runtime than MM in all tested configurations. For \(N=64\) and \(K=8\), HVM reduces the average runtime by approximately \(40.5\%\) compared with MM. 
However, as the response dimension grows with $m=2K^2$, the runtime advantage of HVM over MM may diminish as $K$ increases, as suggested by the complexity analysis in Section~\ref{sec:algorithm}. 
Fortunately, when $m>N$, we can compute the same HVM search direction directly from \eqref{eq:joint-kkt} instead of solving the $m$-dimensional system in \eqref{eq:fast-direction}. This reduces the dimension of the linear system to $O(N)$, potentially improving computational efficiency for larger $K$.

\begin{table}[t]
 \centering
 \caption{Average runtime (ms) of the complete WMMSE procedure.}
 \label{tab:case2-runtime}
  \scriptsize
 \setlength{\tabcolsep}{5pt}
 \begin{tabular}{rrcc}
  \toprule
  $N$ & $K$ & Proposed & MM method\\
  \midrule
  8  & 1 & 98.829  & 212.375  \\
  16 & 2 & 151.497 & 354.010  \\
  32 & 4 & 255.308 & 594.186  \\
  64 & 8 & 648.925 & 1091.523 \\
  \bottomrule
 \end{tabular} \vspace{-0.2cm}
\end{table}

\subsection{Angular Ambiguity Minimization for MIMO Radar}
\label{subsec:radar-ambiguity}

Consider a MIMO radar system with a transmit MA array consisting
of $N_t$ antennas and a fixed receive array. We assume narrowband
far-field propagation and mutually orthogonal transmit waveforms
with unit energy. Let $\bx=[x_1,\ldots,x_{N_t}]^T$ collect the
transmit antenna positions. The feasible set $\mathcal X$ is
given by \eqref{eq:chain-domain} with $B=1$, $N=N_t$, aperture
$D$, and minimum spacing $d=\lambda/2$.
Following~\cite{Ambiguity2025}, we consider the transmit-side
angular ambiguity function, with the receive-array factor
excluded. At zero delay and Doppler mismatches, the angular
response is
\begin{equation}
	S(\bx;\vartheta,\vartheta')
	=
	\sum_{n=1}^{N_t}
	e^{\ii\frac{2\pi}{\lambda}x_n
		(\sin\vartheta-\sin\vartheta')},
	\label{eq:radar-response}
\end{equation}
where $\vartheta$ and $\vartheta'$ denote the target and test
directions, respectively. We minimize the following normalized angular ambiguity power over $\bx\in\mathcal X$:
\begin{equation}
	F_\infty(\bx)
	=
	\frac{1}{\pi^2N_t^2}
	\int_{-\pi/2}^{\pi/2}\!\int_{-\pi/2}^{\pi/2}
	|S(\bx;\vartheta,\vartheta')|^2
	\,d\vartheta\,d\vartheta'.
	\label{eq:radar-continuous}
\end{equation}
Furthermore, we show that the double integral in \eqref{eq:radar-continuous} can be evaluated
analytically. Let $J_\nu$ denote the Bessel function of the first
kind of order $\nu$. Expanding the squared magnitude and applying
the identity
$\pi^{-1}\int_{-\pi/2}^{\pi/2}e^{\ii t\sin\vartheta}
\,d\vartheta=J_0(t)$ gives
\begin{equation}
	F_\infty(\bx)
	=
	\frac{1}{N_t^2}
	\sum_{n=1}^{N_t}\sum_{j=1}^{N_t}
	K_\infty(x_n-x_j),
	\label{eq:radar-bessel-objective}
\end{equation}
where $K_\infty(\delta)=J_0(2\pi\delta/\lambda)^2$. This expression
evaluates the continuous objective without the angular discretization in~\cite{Ambiguity2025}.

For comparison, the sampled objective
in~\cite{Ambiguity2025} uses $M$ equally spaced
angles $\vartheta_a=-\pi/2+(a-1)\pi/(M-1)$. With the same
power normalization, it is written as
\begin{equation}
	\begin{split}
		F_M(\bx)
		&=
		\frac{1}{N_t^2M^2}
		\sum_{a=1}^M\sum_{b=1}^M
		|S(\bx;\vartheta_a,\vartheta_b)|^2\\
		&=
		\frac{1}{N_t^2}
		\sum_{n=1}^{N_t}\sum_{j=1}^{N_t}
		K_M(x_n-x_j),
	\end{split}
	\label{eq:radar-quadrature}
\end{equation}
where
$K_M(\delta)=
\left|M^{-1}\sum_{a=1}^M
e^{\ii(2\pi/\lambda)\delta\sin\vartheta_a}\right|^2$.
Both objectives \eqref{eq:radar-bessel-objective} and \eqref{eq:radar-quadrature} admit the unified representation
\eqref{eq:model-composite}. For $F_M$, stacking the real and
imaginary parts of the $M^2$ responses
$S(\bx;\vartheta_a,\vartheta_b)$ gives $m=2M^2$ and
$\Psi(\bu)=\|\bu\|^2/(N_t^2M^2)$. For $F_\infty$, we take
$\bv_n(x_n)=\mathbf e_nx_n$ and $\Psi(\bu)=F_\infty(\bu)$,
where $\mathbf e_n$ is the $n$th standard basis vector in
$\R^{N_t}$. This gives $\bu(\bx)=\bx$ and $m=N_t$.
For this representation, we construct the curvature bound
directly from the kernel rather than using the standard
response-based construction.
Writing $t=2\pi\delta/\lambda$, the kernel derivatives are
$K_\infty'(\delta)=-(4\pi/\lambda)J_0(t)J_1(t)$ and
$K_\infty''(\delta)=(4\pi^2/\lambda^2)
[2J_1(t)^2-J_0(t)^2+J_0(t)J_2(t)]$.
The gradient and Hessian are therefore
$
		\frac{\partial F_\infty(\bx)}{\partial x_n}
		=
		\frac{2}{N_t^2}
		\sum_{j=1}^{N_t}K_\infty'(x_n-x_j),
		$ 
		and $
		\nabla^2F_\infty(\bx)
		=
		\operatorname{Diag}(\bm\kappa^{\rm ker})+\mathbf A,
$
where
$\kappa_n^{\rm ker}=(2/N_t^2)
\sum_{j=1}^{N_t}K_\infty''(x_n-x_j)$ and
$A_{nj}=-(2/N_t^2)K_\infty''(x_n-x_j)$.
Accordingly, we construct the following upper bound for
the Hessian $\nabla^2 F_\infty(\bx)$:
\begin{equation}
	\widehat{\mathbf H}(\bz)
	=
	\operatorname{Diag}\left(
	\chi_\varepsilon(\bm\kappa^{\rm ker}(\bx(\bz)))
	\right)
	+\mathbf A(\bx(\bz)).
	\label{eq:radar-kernel-metric}
\end{equation}
Since $\mathbf A\succeq0$ and
$\chi_\varepsilon(t)-t=\chi_\varepsilon(-t)>0$,
we have $\widehat{\mathbf H}\succeq0$ and
$\widehat{\mathbf H}-\nabla^2F_\infty\succeq0$.
Moreover, the real analyticity of the Bessel kernel
ensures that the construction satisfies the assumptions of
Theorem~\ref{prop:curvature}-\ref{thm:saddle}.

Replacing $K_\infty$ with $K_M$ gives the same curvature construction for the sampled objective $F_M$. The computational complexity is $O(MN_t^2+N_t^3)$ for the quadrature implementation and $O(N_t^3)$ for the Bessel implementation per HVM iteration, while both implementations retain the $O(N_t^3)$ cost of dense Cholesky factorization. As discussed in Section~\ref{sec:algorithm}, the response dimension $m=N_t$ does not reduce the size of the
linear system used to compute the search direction.
Nevertheless, the Bessel formulation reduces the computational cost by avoiding angular quadrature.

\begin{figure}[t]
	\centering
	\includegraphics[width=\columnwidth]{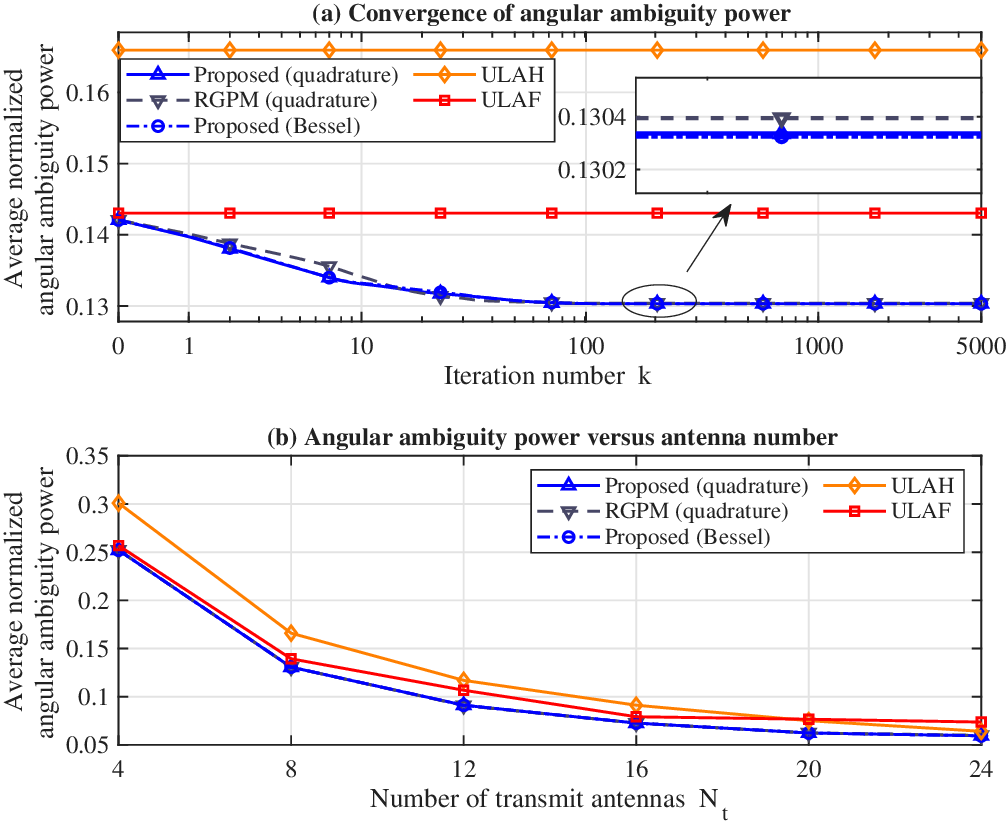}
	\caption{Average continuous angular ambiguity power $F_\infty$ versus (a) iteration number and (b) transmit antenna number.}
	\label{fig:case5-radar} \vspace{-0.2cm}
\end{figure}

We compare two implementations of HVM, denoted as Proposed (quadrature) and Proposed (Bessel), which minimize the sampled objective $F_M$ and the continuous objective $F_\infty$, respectively. Rosen's gradient projection method (RGPM)~\cite{Ambiguity2025}, which also minimizes $F_M$, is included for comparison, along with the fixed-position benchmarks ULAH and ULAF. 
Both HVM implementations use $\varepsilon=10^{-3}$, $\beta=0.5$, and $\sigma=0.1$. 
Each algorithm terminates when the KKT residual for its respective objective satisfies $\mathcal G\le10^{-6}$, subject to a maximum of $5000$ updates.
For $F_M$, the angular grid is fixed throughout each run.
Following the sampling and broadside mainlobe conditions
in~\cite{Ambiguity2025}, we choose, for the even values of
$N_t$ considered here,
$
		M=1+\lceil\max\{
		{\pi}/{\arcsin(\lambda/D)},{\pi}/{
			\arcsin(
			{2\lambda}/{(4D-(N_t-2)\lambda)}
			)}
		\}\rceil.
$
Because $F_M$ generally differs from $F_\infty$ at finite
$M$, all curves in Fig.~\ref{fig:case5-radar} evaluate
the resulting arrays using $F_\infty$.

Fig.~\ref{fig:case5-radar} (a) shows the average continuous angular ambiguity power versus the number of iterations for $N_t=8$ and $D=11.5\lambda$. 
The angular grid size is set to $M=64$ for both
Proposed (quadrature) and RGPM.
Both HVM implementations reduce the ambiguity power slightly faster than RGPM in the early iterations and achieve lower final values.  Fig.~\ref{fig:case5-radar} (b) presents the results for different numbers of transmit antennas under a fixed aperture $D=12\lambda$. The two HVM implementations generally achieve slightly lower ambiguity powers than RGPM, while all three methods consistently outperform the fixed-position ULAs.

Table~\ref{tab:case5-runtime} reports the average runtime for different $N_t$ with residual aperture $W=D-(N_t-1)d=6\lambda$. Proposed (Bessel) is faster than both quadrature methods for $N_t\ge8$, although its advantage is limited for small arrays. For instance, at $N_t=8$, it is only $1.31$ and $1.06$ times faster than Proposed (quadrature) and RGPM, respectively, and it is slower than both methods at $N_t=4$. In contrast, at $N_t=32$, these speedups increase to approximately $3.24$ and $11.35$, respectively. This behavior is consistent with the complexity analysis in Section~\ref{sec:algorithm}, since the Bessel formulation reduces the objective evaluation cost but retains the $O(N_t^3)$ direction computation.

\begin{table}[t]
 \centering
 \caption{Average solver runtime (ms) for angular ambiguity minimization.}
 \label{tab:case5-runtime}
  \scriptsize
 \setlength{\tabcolsep}{3pt}
 \renewcommand{\arraystretch}{1.12}
 \begin{tabularx}{\columnwidth}{@{}r *{3}{>{\centering\arraybackslash}X}@{}}
  \toprule
  $N_t$ & \shortstack{Proposed\\(quadrature)}
  & \shortstack{RGPM\\(quadrature)} & \shortstack{Proposed\\(Bessel)}\\
  \midrule
  4  & 8.4924 & 4.7494 & 10.423\\
  8  & 21.623 & 17.515 & 16.486\\
  16 & 143.34 & 544.27 & 82.35\\
  20 & 278.05 & 507.14 & 181.37\\
  24 & 604.53 & 1050.7 & 229.28\\
  28 & 681.82 & 1864.3 & 297.95\\
  32 & 1044.2 & 3653.6 & 322.02\\
  \bottomrule
 \end{tabularx} \vspace{-0.2cm}
\end{table}

\vspace{-0.0cm}
\section{Conclusion}
\label{sec:conclusion}

{This paper developed a unified framework for position optimization of one-dimensional MA arrays under aperture and minimum spacing constraints.} By representing the objectives through additive antenna responses, we derived a common Hessian structure that captures the coupling among antenna positions. Based on this structure, the proposed HVM algorithm performs Riemannian gradient descent using the Hadamard sphere parametrization and a specially constructed Hessian-based metric. {The search direction is computed by solving tridiagonal linear systems within each array and a reduced system for the response coupling, with $O(N)$ complexity for a fixed response dimension.} We proved that the entire position sequence converges to a KKT point and, under random interior initialization, almost surely to a second-order KKT point. Numerical results in communication and sensing applications demonstrated improved objective values with substantially reduced runtime. 

Future work will focus on extending the proposed framework to planar or higher dimensional MA arrays, where the minimum distance and aperture constraints become more involved. Such extensions therefore require new approaches to handling the geometric constraints while preserving the computational efficiency and convergence guarantees of the proposed algorithm.

\vspace{-0.2cm}

\bibliographystyle{IEEEtran}
\bibliography{references}
\end{document}